\documentclass[journal=jctcce,manuscript=article,layout=twocolumn]{achemso}
\SectionNumbersOn
\usepackage[version = 4]{mhchem} 
\usepackage{graphicx}
\usepackage{float}
\usepackage{xcolor}

\usepackage[T1]{fontenc}
\usepackage{hyperref}
\usepackage{booktabs}

\usepackage{bm}
\usepackage{braket}
\usepackage{amsfonts}
\usepackage{amsmath}
\usepackage{amssymb}
\usepackage{cleveref}
\usepackage[varg]{txfonts}
\usepackage[font=footnotesize,labelfont=bf]{caption}
\usepackage[small]{titlesec}

\newcommand{\rvec}{\mathbf{r}}

\newcommand{\cpot}{|\mathbf{r}-\mathbf{r}'|}
\newcommand{\occ}{\mathrm{occ}}
\newcommand{\uno}{\mathrm{uno}}
\newcommand{\ima}{\mathrm{i}}

\newcommand{\riv}{\mathrm{RI-V}}
\newcommand{\rirs}{\mathrm{RI-RS}}

\usepackage{longtable}
\usepackage{silence}
\author{Francisco A. Delesma}
\affiliation{Institute of Physical and Theoretical Chemistry, University of W\"urzburg, 97074 W\"urzburg, Germany.}
\altaffiliation{Equal contribution}
\email{francisco.delesma@uni-wuerzburg.de }
\author{Moritz Leucke}
\affiliation{Institute of Physical and Theoretical Chemistry, University of W\"urzburg, 97074 W\"urzburg, Germany.}
\altaffiliation{Equal contribution}
\author{Patrick Rinke$^{\P,\S}$}
\affiliation{Department of Physics, TUM School of Natural Sciences, Technical University of Munich, 85748 Garching, Germany}
\affiliation{Atomistic Modeling Center, Munich Data Science Institute, Technical University of Munich, 85748 Garching, Germany}
\affiliation{Munich Center for Machine Learning (MCML), 85748 Garching, Germany}
\author{Dorothea Golze}
\affiliation{Institute of Physical and Theoretical Chemistry, University of W\"urzburg, 97074 W\"urzburg, Germany.}
\email{dorothea.golze@uni-wuerzburg.de }

\title{Massively Parallel Low-Scaling Random Phase Approximation for Large Finite Systems: Application to Covalent Organic Frameworks}

\let\oldmaketitle\maketitle
\let\maketitle\relax

\begin{document}
\linespread{1.1}
\fontsize{10}{12}\selectfont
\twocolumn[
  \begin{@twocolumnfalse}
    \oldmaketitle
    \begin{abstract}
\fontsize{10}{12}\selectfont
Canonical implementations of the random phase approximation (RPA) in electronic structure theory scale as $\mathcal{O}(N^4)$ with system size $N$, limiting practical calculations to a few hundred atoms. 
In this work, we present a low-scaling RPA implementation for finite systems within the numeric atom-centered orbital framework based on the space-time method and the real-space resolution of the identity (RI-RS). To generate the real-space grids required by the RI-RS approximation, we introduce a new automated framework based on active-learning that produces compact and transferable grids for any localized basis set. The accuracy of the implementation is assessed using the Thiel test set, comprising 28 small organic molecules, as well as large finite clusters up to a few hundred atoms in size. The low-scaling RPA energies agree with the canonical reference with mean absolute errors below 0.025~meV per electron for total energies and below 1.30~meV for atomization energies. The computational performance is evaluated on one-, two-, and three-dimensional finite model systems of more than 1000 atoms using triple-$\zeta$ quality basis sets, confirming the expected $\mathcal{O}(N^3)$ scaling in all cases. Strong scaling is demonstrated up to $\sim$50,000 CPU cores, and GPU acceleration is assessed on a state-of-the-art exascale supercomputer. Using non-periodic bilayer models of the covalent organic framework COF-1, we provide low-scaling RPA reference energies for interlayer interactions and stacking energetics against which dispersion-corrected density functional theory methods are assessed.
    \end{abstract}
  \end{@twocolumnfalse}
  ]
\begin{tocentry}
\centering
\includegraphics[width=1.0\columnwidth]{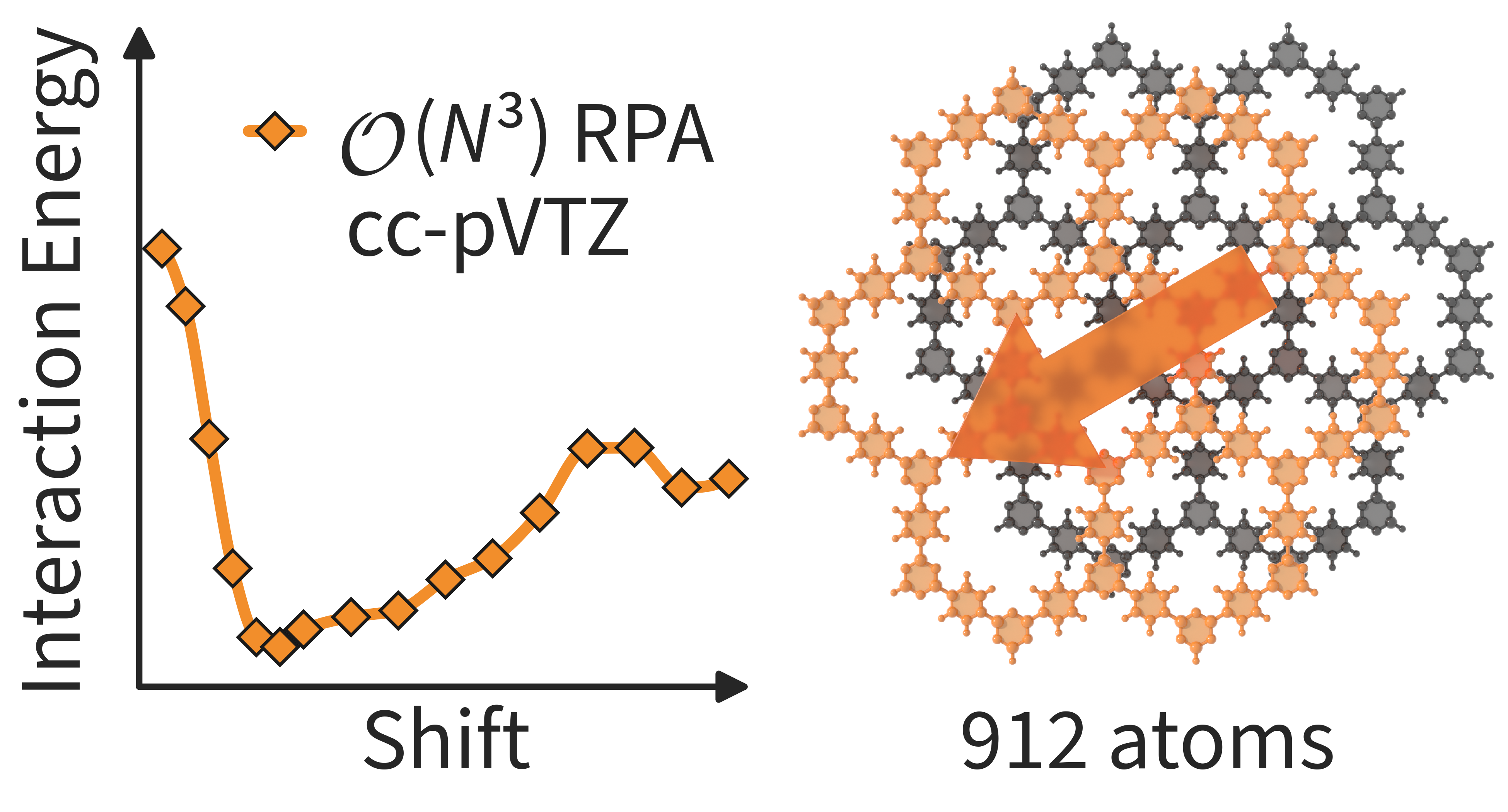}
\end{tocentry}

\section{Introduction}

Kohn--Sham (KS) density functional theory (DFT)\cite{Hohenberg1964,Kohn1965} is the workhorse of computational chemistry and materials science because of its balance between accuracy and computational cost. Semilocal and hybrid functionals, however, miss long-range dispersion interactions.\cite{Cohen2012,Klimes2012} Dispersion corrections are commonly added, but their parameters are fitted to reference data,\cite{Grimme2016,Tkatchenko2009,MBD} so their accuracy for other types of systems is not guaranteed.\cite{Emrem2022} This calls for first-principles methods that describe dispersion and remain affordable for large systems.

The random phase approximation (RPA), formulated within the adiabatic-connection fluctuation-dissipation theorem,\cite{rpa_bohm1953,rpa_gellmann1957,Furche2001,Eshuis2012,RPARen2012} has emerged as a promising post-KS approach to electron correlation in molecules,\cite{Ren2011,Paier2012} surfaces,\cite{Ren2009,Schimka2010} and solids.\cite{Harl2009,Harl2010} The RPA correlation energy is nonlocal and contains long-range dispersion interactions without empirical parameters.\cite{RPARen2012,Eshuis2012} It describes dispersion-bound molecular complexes reliably,\cite{Eshuis2011,Nguyen2020} and its error does not grow with system size.\cite{Nguyen2020}

Layered materials are typical dispersion-bound systems: their layers are held together by van der Waals interactions. For layered bulk materials\cite{Bjorkman2012,Emrem2022} and for bilayers of transition metal dichalcogenides (TMDCs),\cite{Emrem2024} RPA interlayer energies have served as the reference for testing dispersion-corrected functionals. Two-dimensional (2D) covalent organic frameworks (COFs) are layered materials as well. They are porous crystals in which organic building blocks are linked by covalent bonds within each layer,\cite{Diercks2017} and they are of interest for a broad range of applications.\cite{Geng2020} 
For COF-1,\cite{Cote2005} empirical dispersion corrections disagree on the potential energy surfaces (PESs) for the lateral shift of the layers, not only quantitatively but also qualitatively.\cite{Bas2024}
Which of the corrections, if any, reproduces the stacking energetics cannot be decided without an RPA reference.

Periodic RPA calculations are in principle possible, but they require $k$-point sampling in addition to large basis sets. An attractive alternative is to model the layered material by finite bilayer flakes of increasing  size, which avoids Brillouin-zone sampling altogether and permits the use of the same basis-set hierarchy as for molecules to assess convergence. For COF-1, however, such flakes are out of reach for canonical RPA implementations, which scale as $\mathcal{O}(N^4)$ with system size $N$, limiting routine calculations to about 100--200 atoms.\cite{Eshuis2012,Chen2017}

To reach larger system sizes, several low-scaling RPA algorithms have been developed. A lower scaling has been reached by exploiting locality, either with local correlation domains\cite{Kallay2015} or in an atomic-orbital (AO) formulation.\cite{Schurkus2016,Luenser2017,Graf2018,Drontschenko2021} Most other proposed algorithms scale cubically and are based on the space-time method,\cite{Rojas1995,Rieger1999} which evaluates the polarizability in imaginary time and was first applied to RPA with plane waves.\cite{Kaltak2014_JCTC,Kaltak2014_PRB} With atom-centered basis functions, the key choice is how to represent the products of two basis functions: it decides which operations dominate the cost and how accurate the result is. Wilhelm et al.\ use a global resolution of the identity (RI) in the overlap metric together with sparse tensor contractions, which require specialized tensor libraries.\cite{Wilhelm2016} The pair-atomic (local) RI expands each product in auxiliary functions on the same two atoms.\cite{Forster2020,Spadetto2023,Shi2024} It makes the RI coefficients sparse, but it needs very large auxiliary basis sets, or an additional projection step, to converge the correlation energy.\cite{Spadetto2023} 

The real-space RI (RI-RS), introduced by Duchemin and Blase,\cite{BlaseRPA,BlaseGW}
and since adopted by others,\cite{Delesma2024,Tyagi2026,Graml2026} is a very promising alternative. It expands the products on a small set of real-space points, so that only matrix--matrix multiplications remain and no tensor contractions are needed. RI-RS is close in spirit to interpolative separable density fitting (ISDF),\cite{LuYing2015,LuThicke2017,Hu2017} because both approximate a product of two basis functions using only the values of the two functions at a few real-space points. They differ in their fitting targets: ISDF fits the approximation directly to the products themselves, whereas RI-RS fits to the standard RI with the Coulomb metric (RI-V), thereby reproducing RI-V accuracy.\cite{BlaseRPA} Combined with the space-time method, RI-RS yields low-scaling RPA and $GW$ algorithms.\cite{BlaseRPA,BlaseGW,Tyagi2026} However, the favorable scaling has so far been demonstrated for low-dimensional systems, namely quasi-one-dimensional (1D) molecules and 2D flakes, and it is unclear whether it carries over to three-dimensional (3D) systems at practically relevant system sizes. 

The RI-RS approach is not only promising for its computational efficiency, but it also retains high accuracy. We showed this in our previous work, where we implemented the RI-RS approach in the all-electron code FHI-aims, which uses numeric atom-centered orbitals (NAOs).\cite{Delesma2024} RI-RS reproduces the RI-V correlation energy of RPA with a mean absolute error (MAE) of 0.025~meV per electron for the Thiel benchmark set.\cite{thielset} Hartree--Fock (HF), second-order  M{\o}ller-Plesset perturbation theory (MP2), coupled-cluster and $GW$ results are reproduced with good accuracy as well, and the errors do not grow with system size. That work used the real-space grids of Duchemin and Blase,\cite{BlaseRPA,BlaseGW} which are not transferable: each grid is optimized for one element and one basis set. Our tests were therefore restricted to two Gaussian-type orbital (GTO) basis sets of triple-$\zeta$ quality, and RI-RS was used only within canonical RPA, which retains the $\mathcal{O}(N^4)$ scaling.

Three things are therefore still missing. First, a systematic way to generate compact and accurate RI-RS grids for any element and any all-electron basis set. Second, a demonstration that the low scaling of RI-RS carries over to 3D systems and to an all-electron NAO framework. Third, an efficient parallelization of the method on current supercomputers with hybrid CPU/GPU architectures.

 In this work, we present a highly accurate, massively parallel, low-scaling RPA implementation for finite systems in an all-electron NAO framework. Our approach combines RI-RS with the space-time method and minimax frequency grids. We also introduce an active-learning framework using Bayesian optimization to generate compact RI-RS grids for NAOs and GTOs up to quadruple-$\zeta$ quality. We show that our algorithm together with our newly developed RI-RS grids is highly accurate for small molecules and large finite systems, with no dependence on size or dimensionality. For 1D chains, 2D flakes and 3D clusters, the scaling with respect to system size is at most cubic and in all three cases we reach system sizes of more than 1000 atoms at triple-$\zeta$ quality. We further demonstrate strong scaling up to $\sim$ 50,000 CPU cores and significant GPU speed-up on exascale high-performance computing platforms. The largest calculation, a single-layer COF-1 flake with 1062 atoms and 34,074 basis functions, is to our knowledge the largest all-electron RPA correlation-energy calculation reported to date in terms of basis functions; the previous largest one had 22,778.\cite{Spadetto2023}  Finally, we apply our algorithm  to establish an RPA reference for the interlayer interactions of COF-1. 
 
The paper is organized as follows. Section~\ref{sec:theory} presents the theory, covering the space-time formulation of the irreducible polarizability and the evaluation of the RPA correlation energy. In Section~\ref{sec:grid_generation}, the workflow for the generation of the RI-RS grids is introduced. The implementation details and computational details are summarized in Sections~\ref{sec:implementation_details} and \ref{sec:computational_details}. Section~\ref{sec:results} presents the accuracy and performance assessments of the method, including its scaling with system size, strong scaling, and GPU acceleration. Finally, Section~\ref{sec:showcase} presents an application to the interlayer interaction energies of COF-1 bilayers. Conclusions are drawn in Section~\ref{sec:conclusions}.

\section{Theory}\label{sec:theory}

In this section, we outline the space-time formulation of the RPA method within the RI-RS approximation and present the working equations for evaluating the RPA correlation energy. We first review the standard RI approximation with the Coulomb metric, which serves as the reference for the RI-RS approach. We then present the space-time formulation of the RPA correlation in a general auxiliary basis and finally combine both ingredients to obtain the RI-RS RPA working equations.  Throughout this section, we consider closed-shell systems and real-valued orbitals. Indices $p,q,s,t$  denote general molecular orbitals (MOs); $i,j$ ($a,b$) denote occupied (virtual) KS orbitals; $\mu,\nu,\lambda,\sigma$ AOs; $P,P',Q,Q'$ auxiliary basis functions (ABFs); and $k,k'$ real-space grid points.

\subsection{Resolution-of-the-Identity Approach}\label{sec:ri_theory}

The two-electron four-center Coulomb integrals (4c-CIs) are given in Mulliken notation by 
\begin{equation}
    (pq|st) = \iint d\rvec d\rvec' \frac{\psi_{p}(\rvec)\psi_{q}(\rvec)\psi_{s}(\rvec')\psi_{t}(\rvec')}{\cpot} \label{4c_ci_mo}
\end{equation}
where $\psi_{p}(\rvec)$ are MOs (also called single-particle orbitals). The MOs are expanded in a set of atom-centered basis functions $\{\phi_{\mu}\}$, 
\begin{equation}
    \psi_{p}(\rvec) = \sum_{\mu} c_{\mu p} \phi_{\mu}(\rvec)  \label{lcao_exp}
\end{equation}
where $ c_{\mu p}$ are the MO coefficients. Inserting Eq.~\eqref{lcao_exp} into Eq.~\eqref{4c_ci_mo}, the 4c-CI in AO representation is expressed as
\begin{equation}
    (pq|st) = \sum_{\mu\nu\lambda\sigma} c_{\mu p}c_{\nu q} c_{\lambda s}c_{\sigma t}(\mu\nu|\lambda\sigma), \label{4c_ci_transform}
\end{equation}
with
\begin{equation}
    (\mu\nu|\lambda\sigma) = \iint d\rvec d\rvec' \frac{\phi_{\mu}(\rvec)\phi_{\nu}(\rvec)\phi_{\lambda}(\rvec')\phi_{\sigma}(\rvec')}{\cpot} \label{4c_ci_ao}
\end{equation}
The number of 4c-CIs grows as $\mathcal{O}(N_{\mathrm{bas}}^{4})$ with the number of basis functions  $N_{\mathrm{bas}}$, which makes their evaluation, storage, and transformation a major bottleneck for correlated methods such as RPA. 
In the RI approximation,~\cite{Whitten73,Dunlap79,Vahtras93,Feyereisen93,Weigend02} the products of the AOs, $\{\phi_{\mu}\phi_{\nu}\}$, are expanded as a linear combination of $N_{\mathrm{aux}}$ ABFs $\{ \phi_P(\mathbf{r}) \}$, 
\begin{equation}
   \rho_{\mu\nu}(\mathbf{r})= \phi_{\mu}(\mathbf{r})\phi_{\nu}(\mathbf{r}) \approx  \sum_{P} A_{\mu\nu}^{P}\phi_{P}(\mathbf{r}) = \tilde{\rho}_{\mu\nu}(\mathbf{r})\label{ri_def}
\end{equation}
where $A_{\mu\nu}^{P}$ are the RI fitting coefficients, which are determined by minimizing the error of the Coulomb self-repulsion of the fitting residual, 
\begin{equation}
\min_{A_{\mu\nu}^{P}}\left(\rho_{\mu\nu}-\tilde{\rho}_{\mu \nu} | \rho_{\mu\nu}-\tilde{\rho}_{\mu\nu}\right)\label{eq:Coulomb_error}
\end{equation}
which yields
\begin{equation}
    [A_{\mu\nu}^{P}]_{\riv} = \sum_{Q}(\mu\nu|Q)V^{-1}_{QP}, \label{ovlp3fn_ao}
\end{equation}
where
\begin{equation}
    (\mu\nu|Q) = \iint d\rvec d\rvec' \frac{\phi_{\mu}(\rvec)\phi_{\nu}(\rvec)\phi_{Q}(\rvec')}{\cpot}, \label{3c_ci_ao}
\end{equation}
and
\begin{equation}
    V_{QP} = \iint d\rvec d\rvec'\frac{\phi_{Q}(\rvec)\phi_{P}(\rvec')}{\cpot}\label{2c_ci_ao}
\end{equation}
are the three- and two-center Coulomb integrals, respectively. Inserting the fitted densities, the 4c-CIs are approximated as
\begin{equation}
    (\mu\nu|\lambda\sigma) \approx \sum_{PQ}(\mu\nu|P)V_{PQ}^{-1}(Q|\lambda\sigma) = \sum_{P}B_{\mu\nu}^{P}B_{\lambda\sigma}^{P}\label{4c_ci_sym}
\end{equation}
where 
\begin{equation}
    [B_{\mu\nu}^P]_{\riv}=\sum_{Q}[A_{\mu\nu}^Q]_{\riv}V_{PQ}^{1/2}=\sum_{Q}(\mu\nu|Q)V_{PQ}^{-1/2}
    \label{ovlp3_fn_symetric}
\end{equation}
are the three-center integrals in the Coulomb orthonormalized auxiliary basis. Equation~\eqref{4c_ci_sym} requires only three- and two-center integrals,  reducing the storage from $\mathcal{O}(N_{\mathrm{bas}}^4)$ to $\mathcal{O}(N_{\mathrm{bas}}^2 N_{\mathrm{aux}})$. 
Inserting Eq. \eqref{4c_ci_sym} into Eq. \eqref{4c_ci_transform}, we obtain the RI reformulation of the 4c-CIs: \begin{equation} (pq|st) \approx \sum_{P} O_{pq}^{P} O_{st}^{P}. \label{4c_ci_from_o} \end{equation} 
Here, the auxiliary quantities $O_{pq}^{P}$  are obtained through MO transformation of Eq. \eqref{ovlp3_fn_symetric}: 
\begin{equation} O_{pq}^{P} = \sum_{\mu\nu} c_{\mu p} c_{\nu q} [B_{\mu\nu}^{P}]_{\mathrm{RI-V}}. \label{ovlp3_fn_mo}
\end{equation}

Beyond the reconstruction of the 4c-CIs, these quantities can also be used to efficiently evaluate other important electronic-structure properties, such as the HF exact-exchange (EXX) energy, $E_{x}^{\mathrm{HF}}$. For a closed-shell restricted HF formalism, the exchange energy can be expressed within the RI approximation as 
\begin{equation} 
E_x^{\mathrm{HF}} \approx -\sum_{ij}^{\mathrm{occ}}\sum_P O_{ij}^{P} O_{ij}^{P}, \label{riv_hf} 
\end{equation}
where $i,j$ are the occupied KS orbitals. 

\subsection{Real-Space Resolution of the Identity}

The RI-V coefficients in Eq.~\eqref{ovlp3fn_ao} couple the AO pair index $\mu\nu$ and the auxiliary index $P$ through the three-center integrals. In the RI-RS approach of Duchemin and Blase~\cite{BlaseRPA}, this coupling is removed by further approximating the coefficients as a sum over $N_k$ real-space grid points $\{\rvec_k\}$,
\begin{equation}
    \left[A_{\mu\nu}^P\right]_{\rirs}= \sum_{k}\phi_{\mu}(\mathbf{r}_k) \phi_{\nu}(\mathbf{r}_k)  Z_{kP} = \sum_{k} D_{\mu\nu}^{k}Z_{kP} ,\label{ovlp3fn_ao_rirs}
\end{equation}
where $D_{\mu\nu}^{k} = \phi_{\mu}(\mathbf{r}_k)\phi_{\nu}(\mathbf{r}_k)$ is the AO pair product evaluated at grid point $\mathbf{r}_k$. The coefficients $Z_{kP}$ are obtained, independently for each $P$, by the least-squares fit of the RI-RS coefficients to the  RI-V reference,
\begin{equation}\label{minz1}
    \min_{Z_{k P}}\sum_{\mu\nu}\left([A_{\mu\nu}^{P}]_{\text{RI-RS}}-[A_{\mu\nu}^{P}]_{\text{RI-V}}\right)^{2}.
\end{equation}
The corresponding normal equation yields
\begin{equation}
 Z_{kP} = \sum_{k'}R_{kk'}^{-1}\sum_{\mu\nu} D_{\mu\nu}^{k'}\left[A_{\mu\nu}^P\right]_{\riv}
 \label{eq:z_coeff}
\end{equation}
with the Gram matrix 
\begin{equation}
     R_{kk'} = \sum_{\mu\nu} D_{\mu\nu}^k D_{\mu\nu}^{k'}=\left(\sum_{\mu}\phi_{\mu}(\mathbf{r}_k)\phi_{\mu}(\mathbf{r}_{k'})\right)^{2}
     \label{eq:GramS}
\end{equation}
The Gram matrix is the element-wise square of a product of AOs and is therefore inexpensive to construct. The right-hand side of Eq.~\eqref{eq:z_coeff}, in contrast, requires the RI-V coefficients, so that the three-center integrals are still computed once during the fitting step. 
Note that Eq. \eqref{minz1} fits the coefficients directly rather than minimizing the Coulomb error of Eq.~\eqref{eq:Coulomb_error}. The accuracy of RI-RS relative to RI-V is therefore controlled by the choice of the grid.
Because the fitting procedure is linear in the target coefficients, the RI-RS coefficients for the Coulomb orthonormalized integrals defined in Eq. \eqref{ovlp3_fn_symetric} can be obtained directly from the previously determined coefficients $Z_{kP}$ as~\cite{Delesma2024}
\begin{equation}
    [B_{\mu\nu}^{P}]_{\rirs}\approx \sum_{k} D_{\mu\nu}^{k} M_{kP}
\end{equation} 
where
\begin{align}
    M_{kP}&=\sum_{Q} Z_{kQ}V_{QP}^{1/2}\\
    &=\sum_{k'}R_{kk'}^{-1}S_{k'P}\label{eq:m_coeff}
\end{align}
with
\begin{equation}
    S_{kP} = \sum_{\mu\nu} D_{\mu\nu}^{k}\left[B_{\mu\nu}^P\right]_{\riv}\label{eq:codens_times_coeff}
\end{equation}
The coefficients $M_{kP}$ are obtained analogously to those in Eq.~\eqref{eq:z_coeff}, by replacing $[A_{\mu\nu}^{P}]_{\riv}$ with $[B_{\mu\nu}^{P}]_{\riv}$. The same substitution can also be applied to the evaluation of $O_{pq}^{P}$, defined in Eq.~\eqref{ovlp3_fn_mo}. The accuracy and applicability of this approach across a broad range of correlated electronic-structure methods have been demonstrated in our previous work. \cite{Delesma2024}

\subsection{Space-Time RPA for Localized Basis Sets}

The RPA correlation energy is given by~\cite{rpa_bohm1953,rpa_gellmann1957}
\begin{equation}
    E_c = \frac{1}{2\pi} \int_{0}^{\infty} d\omega\, \mathrm{Tr}\left[ \ln\left(1 - \chi^{0}(\ima\omega)\, v\right) + \chi^{0}(\ima\omega)\, v \right], \label{rpa_corr_can}
\end{equation}
where $v(\rvec,\rvec') = 1/|\rvec - \rvec'|$ is the bare Coulomb potential and $\chi^{0}(\rvec,\rvec';\ima\omega)$ is the irreducible polarizability on the imaginary frequency axis. Expanding the logarithm gives
\begin{equation}
    E_c = -\frac{1}{2\pi} \int_{0}^{\infty} d\omega \sum_{n=2}^{\infty} \frac{1}{n}\, \mathrm{Tr}\left[ \left( \chi^{0}(\ima\omega)\, v \right)^{n} \right], \label{rpa_corr_can_taylor}
\end{equation}
which expresses $E_c$ as a sum of ring diagrams of increasing order. Equation~\eqref{rpa_corr_can_taylor} shows that $E_c$ depends on $\chi^{0}$ only through traces of powers of $\chi^{0} v$, a property we use below to move to the auxiliary basis.

In the space-time approach~\cite{Rojas1995,Kaltak2014_PRB}, $\chi^{0}$ is not evaluated as a sum over occupied-virtual pairs in the frequency domain, but in imaginary time as a product of two Green's functions. The KS single-particle Green’s function in imaginary time reads

\begin{equation} \label{eq_mo_green}
G(\rvec,\rvec', \ima\tau) = \left\{
\begin{tabular}{cc}
\ i$\displaystyle\sum_{j}^{\occ}\psi_{j}(\rvec)\psi_{j}(\rvec')e^{-(\epsilon_{j} -\epsilon_{\mathrm{F}})\tau}$ & $(\tau < 0)$ \\
-i$\displaystyle\sum_{a}^{\uno{}}\psi_{a}(\rvec)\psi_{a}(\rvec')e^{-(\epsilon_{a} -\epsilon_{\mathrm{F}})\tau}$ & $(\tau > 0)$ 
\end{tabular}
 \right. ,
\end{equation}
where $\psi_j$ and $\psi_a$ denote occupied and unoccupied KS orbitals with eigenvalues $\epsilon_j$ and $\epsilon_a$, respectively, and $\epsilon_{\mathrm{F}}$ is the Fermi energy.

For a closed-shell system the irreducible polarizability  is given by 
\begin{equation}
    \chi^{0}(\rvec,\rvec',\ima\tau) = -2G(\rvec,\rvec';\ima\tau)G(\rvec',\rvec;-\ima\tau) \label{chi_from_green}
\end{equation}
which corresponds to the independent-particle bubble diagram. The factor of 2 accounts for the spin summation. Expanding the Green's function in  AOs yields
\begin{equation}
    \chi^{0}(\rvec,\rvec',\ima\tau)=-2\sum_{\mu\lambda\sigma \nu}  \phi_{\mu}(\rvec)\phi_{\nu}(\rvec)  G_{\mu\lambda}(\ima\tau)     G_{\sigma\nu}(-\ima\tau) \phi_{\lambda}(\rvec')\phi_{\sigma}(\rvec') \label{chi_from_green_ao}
\end{equation}
with
\begin{equation} \label{eq_ao_green}
G_{\mu\nu}(\ima\tau) = \left\{
\begin{tabular}{cc}
\ i$\displaystyle\sum_{j}^{\occ}c_{\mu j}c_{\nu j}e^{-(\epsilon_{j} -\epsilon_{\mathrm{F}})\tau}$ & $(\tau < 0)$ \\
-i$\displaystyle\sum_{a}^{\uno{}}c_{\mu a}c_{\nu a}e^{-(\epsilon_{a} -\epsilon_{\mathrm{F}})\tau}$ & $(\tau > 0)$ 
\end{tabular}
 \right. .
\end{equation}

Although Eq.~\eqref{chi_from_green_ao} could be evaluated directly on a real-space grid of $N_{\mathrm{grid}}$ points, the two-point nature of $\boldsymbol{\chi}^0$ results in a computational cost that scales as $\mathcal{O}(N_{\text{grid}}^3)$. This cubic scaling quickly becomes prohibitive for large molecular systems. In periodic systems, by contrast, the diagonal representation of the Coulomb operator in the plane-wave basis reduces the computational cost to $\mathcal{O}(N^2)$~\cite{Kaltak2014_PRB}. However, an analogous simplification is not available when using localized basis sets. To circumvent this limitation, we employ the RI approximation, which projects $\boldsymbol{\chi}^0$ onto a compact auxiliary basis, yielding a tractable matrix representation.

\subsection{Space-Time RPA within the RI-RS Approximation}

By inserting the RI expansion from Eq.~\eqref{ri_def} for both AO products in Eq.~\eqref{chi_from_green_ao} and applying the RI-RS approximation in Eq.~\eqref{ovlp3fn_ao_rirs}, the irreducible polarizability can be expressed as:
\begin{equation}
   \chi^0(\rvec,\rvec',\ima\tau) =  \sum_{PQ} \phi_{P}(\rvec) X_{PQ}\phi_{Q}(\rvec') \label{chi_from_rirs}
\end{equation}
where
\begin{equation}
    X_{PQ} =\sum_{kk'} Z_{kP}\chi^0(\rvec_k,\rvec_{k'},\ima\tau) Z_{k'Q}\label{eq:chi_pq}
\end{equation}
and 
\begin{equation}
    \chi^{0}(\rvec_k,\rvec_{k'},\ima\tau) = -2 G(\rvec_k,\rvec_{k'};\ima\tau)G(\rvec_{k'},\rvec_k;-\ima\tau)\label{eq:chi_zero_rk}
\end{equation}
with 
\begin{equation} 
G(\rvec_{k},\rvec_{k}', \ima\tau) = \left\{
\begin{tabular}{cc}
\ i$\displaystyle\sum_{j}^{\occ}\psi_{j}(\rvec_{k})\psi_{j}(\rvec_{k}')e^{-(\epsilon_{j} -\epsilon_{\mathrm{F}})\tau}$ & $(\tau < 0)$ \\
-i$\displaystyle\sum_{a}^{\uno{}}\psi_{a}(\rvec_{k})\psi_{a}(\rvec_{k}')e^{-(\epsilon_{a} -\epsilon_{\mathrm{F}})\tau}$ & $(\tau > 0)$ 
\end{tabular}
 \right. , \label{eq:green_rk}
\end{equation}
are the irreducible polarizability and single-particle Green's function evaluated on the grid points. With this representation, the traces in Eq.~\eqref{rpa_corr_can_taylor} become matrix traces in the auxiliary basis. For $n = 1$, for instance, 
\begin{equation}
\mathrm{Tr}[\chi^{0} v] = \iint d\rvec\, d\rvec'\, \chi^{0}(\rvec,\rvec')\, v(\rvec',\rvec) = \sum_{PQ} X_{PQ} V_{QP}
\end{equation}
and in general, using Eq.~\eqref{2c_ci_ao} and the cyclic invariance of the trace,
\begin{equation}
    \mathrm{Tr}\left[ \left( \chi^{0} v \right)^{n} \right] = \mathrm{Tr}\left[ \left( \mathbf{X}\mathbf{V} \right)^{n} \right] = \mathrm{Tr}\left[ \left( \mathbf{V}^{1/2}\mathbf{X}\mathbf{V}^{1/2} \right)^{n} \right] = \mathrm{Tr}\left[ \boldsymbol{\Pi}^{n} \right], \label{trace_first_order}
\end{equation}
where
\begin{align}
    \Pi(\ima\tau)_{PQ} = &\sum_{P'Q'}V^{1/2}_{PP'}\, X_{P'Q'}(\ima\tau)V^{1/2}_{Q'Q} \\ = &\sum_{kk'} M_{kP}\chi^0(\rvec_k,\rvec_{k'},\ima\tau) M_{k'Q},
\label{pi_def_general}
\end{align}
is the auxiliary-basis irreducible polarizability. $M_{kP}$ are the Coulomb orthonormalized RI-RS coefficients defined in Eq.~\eqref{eq:m_coeff}.

Resumming the series in Eq.~\eqref{rpa_corr_can_taylor}, the RI-RPA correlation energy becomes
\begin{equation}
    E_c = \frac{1}{2\pi} \int_{0}^{\infty} d\omega\, \mathrm{Tr}\left[ \ln\left( \mathbf{1} - \boldsymbol{\Pi}(\ima\omega) \right) + \boldsymbol{\Pi}(\ima\omega) \right], \label{eq:ri_rpa_ene}
\end{equation}
where $\Pi(\ima\omega)$ is obtained by Fourier transformation of $\Pi(\ima\tau)$, Eq. \eqref{pi_def_general}.
With this reformulation, the computation of the RPA correlation energy involves only dense matrix–matrix multiplications and element-wise operations. Since $N_k$, $N_{\mathrm{aux}}$, and the number of overlapping AO pairs, $N_{\mathrm{pairs}}$, all scale linearly with system size, each computational step scales at most as $\mathcal{O}(N^3)$.

\section{Real-Space Grid Generation}\label{sec:grid_generation}

\subsection{RI-RS Grid Availability}
The construction of compact and accurate real-space grids is an essential aspect of the RI-RS approach. Duchemin and Blase~\cite{BlaseRPA,BlaseGW} optimized the grids by minimizing the difference between the RI-RS and RI-V coefficients for isolated atoms. The grids are pre-optimized for each chemical species and basis set. The molecular grids are constructed by combining the corresponding atomic grids. To date, Duchemin and Blase published optimized RI-RS grids for two all-electron GTO basis sets, covering four elements (H, C, N and O) for cc-pVTZ\cite{BlaseRPA} and 36 elements (H-Kr) for the def2-TZVP.\cite{BlaseGW} For cc-pVTZ, they built the grids from radial shells populated with angular points, and both the radial and the angular distributions of the points were optimized.~\cite{BlaseRPA} For their def2-TZVP basis set, such a shell-based grid served only as a starting point, and the positions of all grid points were then optimized freely with the Broyden–Fletcher–Goldfarb–Shanno  (BFGS) method.~\cite{BlaseGW}

In this work, we present an automated strategy for generating real-space grids for arbitrary localized basis sets using an active-learning strategy based on Bayesian optimization. We used this approach to generate pre-optimized atomic grids for the cc-pVXZ family (X = D, T, Q) and for the NAO \textit{tier}1 and \textit{tier}2 basis sets.

\begin{figure}[t!]
	\centering
	\includegraphics[width=\linewidth]{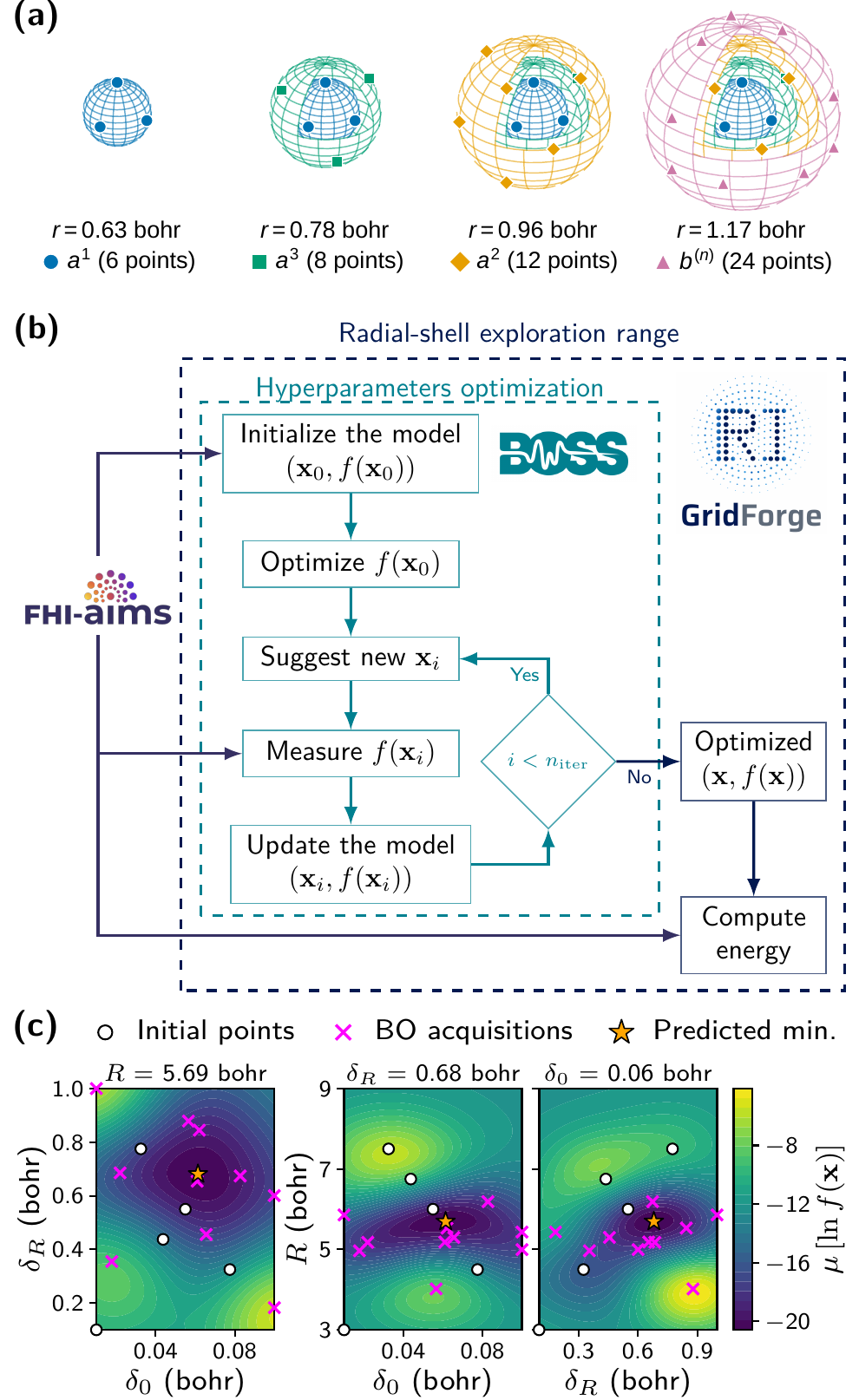}
	\caption{(a) Radial shells 7-10 for the hydrogen atom, where $a^{n}$ and $b^n$ label individual symmetry subsets.
    Inner shells are shown for reference. (b) Workflow of the grid optimization with \texttt{GridForge} (navy box), which scans the number of radial shells over the exploration range. For each number of shells, BOSS (teal box) optimizes the radial parameters $\mathbf{x} = (\delta_0, \delta_R, R)$ by minimizing $f$, the difference between the atomic RI-RS and RI-V coefficients. (c) Model mean $\mu$ of $\ln f(\mathbf{x})$ after the final iteration for the hydrogen atom, for the three 2D projections of the parameter space. In each panel, the parameter not plotted is held at the predicted minimum, with its value given above the panel.}
	\label{fig:boss_workflow}
\end{figure}

\subsubsection{Real-Space Grid Construction}

Our real-space grids are organized in concentric spherical shells of increasing radial distance $r$ from the atomic center. The angular distribution of the grid points on each shell is determined by a predefined sequence of Lebedev point subsets. Figure~\ref{fig:boss_workflow}a shows shells 7--10 for the hydrogen atom using the cc-pVTZ basis set. In this example, the RI-RS grid comprises $N_{\text{shell}}=20$ radial shells, yielding a total of 205 grid points. The construction of the molecular grid by translating each atomic grid to the position of its corresponding nucleus is illustrated in Figure~S1f of the Supporting Information (SI) for alanine.

The radial distances $r_i$ of each shell $i$ are described by a cubic polynomial 
\begin{equation}
	r_i(R,\delta_0,\delta_R) = R\, t_i^{2}(3 - 2t_i) + n\, t_i(1-t_i)\big[\delta_0(1-t_i) - \delta_R\, t_i\big],
	\label{eq:radial_shells}
\end{equation}
with
\begin{equation}
    t_i = \frac{i-1}{n}, \quad n = N_{\mathrm{shell}}-1
\end{equation}
where $i = 1, \dots, N_{\mathrm{shell}}$. The shells start at the nucleus ($r_1 = 0$), adding a single point there, and end at the outer radius ($R$), with a spacing of $\delta_0$ between neighboring shells near the nucleus and $\delta_R$ near the outer radius.

In contrast to the approach of Duchemin and Blase,\cite{BlaseRPA,BlaseGW} our grids retain their shell structure during the optimization procedure, with the angular distribution of the grid points kept fixed and only their radial distribution optimized. The predefined sequence of angular point sets fixes the angular points of each shell, so that for a given $N_{\text{shell}}$ three free parameters remain in the polynomial describing the radial distribution: $R$, $\delta_0$, and $\delta_R$. These parameters are optimized simultaneously by an active-learning strategy. By reducing the dimensionality of the parameter space and employing Bayesian optimization, only a small number of objective function evaluations (15 per value of $N_{\text{shell}}$ in this work) is required, substantially simplifying the search for optimal RI-RS grids.

\subsubsection{Active-Learning Workflow}\label{sec:active_learning}

Our RI-RS grid optimization uses the active-learning framework implemented in BOSS (Bayesian Optimization Software for Science),\cite{boss} originally developed for global exploration of energy landscapes and accelerated structure determination.\cite{boss,Jarvi2020,Jarvi2021,Fang2021} In the present work, we adapt the BOSS framework to optimize the RI-RS grids. BOSS minimizes an objective function $f(\mathbf{x})$ with respect to degrees of freedom $\mathbf{x}$. Here, we define the objective function as
\begin{equation}\label{eq:Forbenius}
	f(\mathbf{x})=\left|\left|[B_{\mu\nu}^{P}]_{\mathrm{RI-RS}}-[B_{\mu\nu}^{P}]_{\mathrm{RI-V}}\right|\right|_{\mathrm{F}},
\end{equation}%
which measures the Frobenius norm of the difference between the RI-RS and RI-V coefficients for an isolated atom as a function of the radial grid parameters $\mathbf{x}=(\delta_0,\delta_R,R)$. 

Figure~\ref{fig:boss_workflow}b illustrates the optimization workflow. The user specifies a range of radial shell numbers $N_\text{shell}$, the bounds of the search space for the three radial parameters, and the path to the executable of the \textit{ab initio} electronic-structure code, in this case FHI-aims, needed to compute $f(\mathbf{x})$ (outer box in Figure~\ref{fig:boss_workflow}b). For hydrogen with the cc-pVTZ basis set, for example, $N_{\mathrm{shell}}$ is scanned over the range [15,25], while the parameters are varied within the intervals $\delta_0 \in [0.01,0.10]$~bohr, $\delta_R \in [0.10,1.00]$~bohr, and $R \in [3.00,9.00]$~bohr.
For each value of $N_{\mathrm{shell}}$, an independent Bayesian optimization is performed using BOSS to determine the optimal set of radial parameters $\mathbf{x}$ (inner box of Figure~\ref{fig:boss_workflow}b).

The optimization starts by generating $N_{\mathrm{init}}$ initial sampling points using a Sobol sequence,\cite{sobol1967distribution} providing a well-distributed coverage of the 3D parameter space. Typically, five initial points are used, as illustrated by the white circles in Figure~\ref{fig:boss_workflow}c. The objective function is evaluated at these points with FHI-aims, and the resulting data pairs $(\mathbf{x}_i,f(\mathbf{x}_i))$ are used to construct a Gaussian process surrogate model of $\ln f(\mathbf{x})$, whose mean $\mu$ is shown in Figure~\ref{fig:boss_workflow}c for three 2D projections of the parameter space, with the third parameter held at the predicted minimum. The spatial correlations between sampled points are described by a radial basis function (RBF) kernel.~\cite{rasmussen2006gaussian}

At each subsequent iteration, BOSS uses the \texttt{elcb} acquisition function to suggest a new parameter configuration (magenta crosses in Figure~\ref{fig:boss_workflow}c), balancing exploration of the parameter space and exploitation of regions with promising objective function values. The progression of the surrogate model and the next acquisition proposed at each stage (orange squares) are shown in Figure~S2 of the SI for iterations 0, 5, and 10. The objective function is then evaluated for the proposed configuration, and the resulting data pair is added to the training set to update the surrogate model. This process is repeated until the maximum number of iterations, $n_{\mathrm{iter}}$, is reached, typically set to 10. Finally, the minimum of the surrogate model is identified (orange star), and the corresponding parameter configuration is selected as the optimized grid for this $N_{\mathrm{shell}}$, with which the target energy is then computed. For the hydrogen cc-pVTZ basis set, for example, the selected grid has
$N_{\text{shell}} = 20$ shells with the optimized parameters $\delta_0=0.061$~bohr, $\delta_R=0.681$~bohr, and $R=5.695$~bohr (Figure~\ref{fig:boss_workflow}c).

Once the BOSS optimizations are completed, we select, among the grids obtained for the different values of $N_{\mathrm{shell}}$, the one with the smallest $N_{\mathrm{shell}}$ whose RI-RS HF energy deviates from the RI-V reference by less than a user-defined threshold, set here to 1~meV per electron. The selected $N_{\mathrm{shell}}$ and the optimal grid parameters, $\mathbf{x}^{*}$, are then stored for each chemical species and basis set. 

We implemented the entire workflow, including the interface with FHI-aims, the scan over  $N_\text{shell}$ ranges and the selection and evaluation of the final grids in the Python tool \texttt{GridForge}. The tool will be released in a separate publication, together with a detailed description of how the sequences of Lebedev point subsets assigned to the successive radial shells are constructed for different basis set families and sizes.

\section{Implementation Details}\label{sec:implementation_details}

\subsection{All-Electron NAO Basis Set}
We implemented the low-scaling RPA approach in the all-electron electronic-structure package FHI-aims,\cite{blum2009,abbott2026} which is based on NAOs defined as
\begin{equation}\label{naodef}
    \phi_{\mu}(\mathbf{r}) = \frac{u_{\mu}(r)}{r} Y_{lm}(\Omega)
\end{equation}
The angular part is described by the spherical harmonics  $Y_{lm}(\Omega)$. The radial part $u_{\mu}(r)$ is evaluated numerically on a grid and is not restricted to a fixed analytic form, allowing for a highly flexible basis set representation. Standard localized basis functions such as GTOs and Slater-type orbitals (STOs) can be regarded as special cases of an NAO where $u_\mu$ are Gaussian or Slater functions represented on a numerical radial grid. 

For RI, the ABFs are also NAOs. In contrast to approaches that employ pre-optimized auxiliary sets obtained from variational procedures,\cite{rimp2_weigend98} FHI-aims constructs the ABFs on-the-fly during runtime. This is achieved by generating all on-site products of the primary NAO basis functions, followed by the elimination of linear dependencies through a Gram–Schmidt orthogonalization procedure.\cite{Ren2012}

For RI-RS, the real-space grid points $\{\mathbf{r}_k\}$ were optimized for the primary basis set of each atomic species using the active-learning workflow, described in Section~\ref{sec:active_learning}. The optimized cubic polynomial parameters for all species and primary basis sets considered in this work are provided in Table~S1 of the SI.

\subsection{Algorithm and Workflow}

\begin{figure*}[t!]
    \centering
    \includegraphics[width=\linewidth]{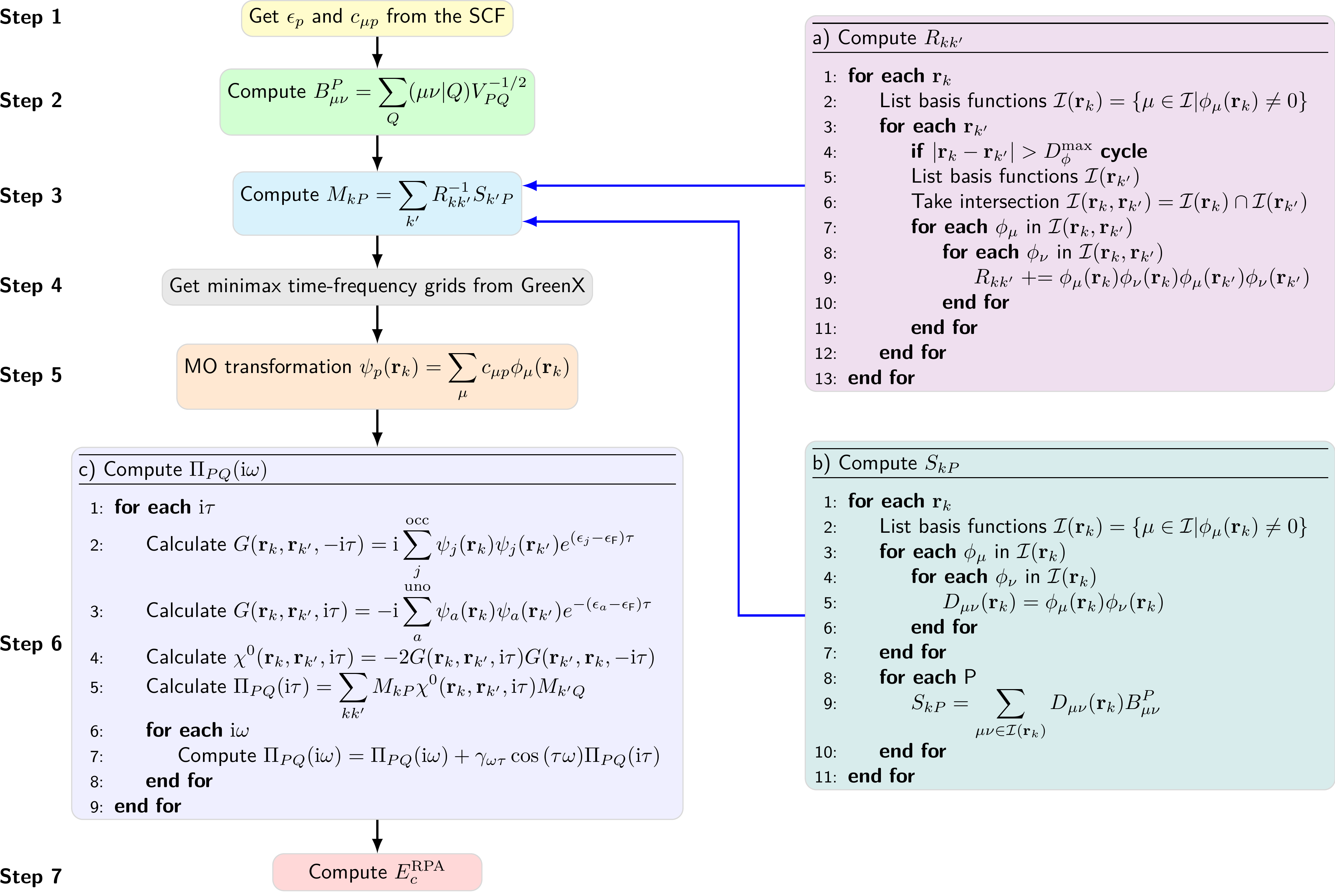}
    \caption{Workflow for computing the low-scaling RI-RS RPA correlation energy. The main column shows Steps 1--7, each in its own color. Panels (a) and (b) show the construction of the matrices $R_{kk'}$ and $S_{kP}$ that enter the RI-RS coefficients $M_{kP}$ (blue arrows). Panel (c) shows the imaginary-time evaluation of the polarizability $\Pi_{PQ}(\ima\omega)$.}
    \label{fig:rpa_workflow}
\end{figure*}

Figure~\ref{fig:rpa_workflow} summarizes the workflow for computing the RPA correlation energy. The calculation starts from a converged self-consistent field calculation, which provides the orbital energies $\epsilon_p$ and the MO coefficients $c_{\mu p}$ (Step~1, yellow). In Step~2 (green), the RI-V coefficients $B_{\mu\nu}^{P}$, Eq.~\eqref{ovlp3_fn_symetric}, are computed. These coefficients are then mapped onto the real-space grid by the RI-RS least-squares fit. This gives the matrix $M_{kP}$  (Step~3, cyan), Eq. \eqref{eq:m_coeff}. The construction of $R_{kk'}$ and $S_{kP}$ is shown in Figures~\ref{fig:rpa_workflow}a and \ref{fig:rpa_workflow}b and discussed below. In Step~4 (gray), the minimax imaginary-time and imaginary-frequency grids are obtained from the GreenX library,\cite{Azizi2023} together with the corresponding cosine-transform weights. The MOs are then evaluated on the real-space grid points $\rvec_k$ (Step~5). 

Finally, in Step~6, the polarizability $\Pi_{PQ}(\ima\omega)$ in the auxiliary basis is computed.  
For each  imaginary-time point, the occupied and unoccupied parts of the Green's function, Eq.~\eqref{eq_mo_green}, are built on the grid. Each part is a separate sum over orbitals. The irreducible polarizability, Eq.~\eqref{chi_from_green}, follows as their product in real space, without an explicit sum over occupied-virtual pairs. This operation scales as $\mathcal{O}(N_k^2)$ with the number of grid points $N_k$. The contraction with $M_{kP}$ is then performed as a dense matrix-matrix multiplication to give $\Pi_{PQ}(\ima\tau)$. 
Rather than accumulating $\Pi_{PQ}(\ima\tau)$ over all imaginary-time points, the cosine transformation is applied on-the-fly at each time step, accumulating the result directly into $\Pi_{PQ}(\ima\omega)$ (Figure~\ref{fig:rpa_workflow}c, lines 6--8),

\begin{equation}
  \Pi_{PQ}(\omega_{n_\omega}) = \sum_{n_\tau=1}^{N_{\mathrm{minimax}}} \gamma_{n_\tau n_\omega}\, \Pi_{PQ}(\tau_{n_\tau})\cos(\tau_{n_\tau}\omega_{n_\omega})  
\end{equation} 
where $N_{\text{minimax}}$ denotes the number of minimax grid points and $\gamma_{n_\tau n_\omega}$ are the cosine transformation weights provided by the GreenX library.\cite{Azizi2023} This accumulation on-the-fly avoids the need to store $\Pi_{PQ}(\ima\tau)$ for all time points simultaneously, reducing the memory requirements of the implementation. The resulting $\Pi_{PQ}(\ima\omega)$ is then used to evaluate the RPA correlation energy (Step~7, red) through Eq.~\eqref{eq:ri_rpa_ene}.

\subsection{Efficient Evaluation of the RI-RS Coefficients}

In the RI-RS approximation, similar to the RI-V approximation, we treat the AO pairs $\mu\nu$ as a compound index $\rho$. Therefore $\mathbf{D}$ is a matrix of dimension $N_{\mathrm{pairs}}\times N_{k}$, so that $\mathbf{R}=\mathbf{D}^{T}\mathbf{D}$ and $\mathbf{S}=\mathbf{D}^{T}\mathbf{B}$. Therefore the RI-RS coefficients, Eq.~\eqref{eq:m_coeff}, reduce to a matrix product $\mathbf{M}=\mathbf{R}^{-1}\mathbf{S}$. This approach was adopted in our previous implementation.\cite{Delesma2024} However, the calculation of large molecular systems faces two major computational challenges. First, the matrix–matrix multiplications required to obtain $\mathbf{R}$ and $\mathbf{S}$ become the dominant computational cost due to the large dimensions of $\mathbf{D}$. Second, storing $\mathbf{D}$ poses a significant memory challenge, as this matrix is considerably larger than the RI-V coefficients, which already represent a substantial memory bottleneck.

To overcome these limitations, we exploit the sparsity and spatial locality of the basis functions. In particular, the construction of $\mathbf{R}$ can be reformulated as a summation over basis-function pairs evaluated at two real-space points:
\begin{equation}
R_{kk'} =\sum_{\mu\nu} \phi_{\mu}(\mathbf{r}_k)\phi_{\nu}(\mathbf{r}_k)
\phi_{\mu}(\mathbf{r}_{k'})\phi_{\nu}(\mathbf{r}_{k'}).
\label{eq:matrixR}
\end{equation}
This locality enables an efficient algorithm, outlined in Figure~\ref{fig:rpa_workflow}a. For each point $\mathbf{r}_k$, the algorithm first identifies the non-zero basis functions and considers only neighboring points $\mathbf{r}_{k'}$ within a cutoff distance $D_\phi^{\max}$, defined by the diameter of the most spatially extended basis function. For each candidate point, the intersection of the corresponding non-zero basis-function lists, $\mathcal{I}(\mathbf{r}_k, \mathbf{r}_{k'})$, is determined, and only basis-function pairs constructed from this intersection contribute to $R_{kk'}$ (Figure~\ref{fig:rpa_workflow}a, lines 1–11). For sufficiently large systems, both the number of neighboring grid points and the size of the intersection set approach constants. Consequently, the computational cost of constructing $\mathbf{R}$ scales formally as $\mathcal{O}(N)$ with system size, in contrast to the $\mathcal{O}(N^3)$ scaling of a dense matrix–matrix multiplication.

The sparse construction of the matrix $\mathbf{S}$ is outlined in Figure~\ref{fig:rpa_workflow}b. As in the construction of $\mathbf{R}$, only basis functions that are non-zero at a given real-space point are considered, thereby defining the corresponding subset of active basis-function pairs (Figure~\ref{fig:rpa_workflow}b, lines 2–7). The multiplication with the RI-V coefficients is then restricted to these pairs (Figure~\ref{fig:rpa_workflow}b, lines 8–10). Since the number of non-zero basis functions per grid point remains approximately constant for sufficiently large systems, the computational cost formally scales as $\mathcal{O}(N^2)$ with system size, compared to $\mathcal{O}(N^3)$ for the corresponding dense matrix–matrix multiplication.

\subsection{Reimplementation of the RI-V Coefficients}
The RI-V coefficients $B_{\mu\nu}^{P}$ are computed from the two- and three-center integrals, $V_{PQ}$ and $(\mu\nu|Q)$. The two-center integrals are evaluated in Fourier space using logarithmic spherical Bessel transforms (logSBT).\cite{Talman1984,Talman2003} 

A Fourier-space treatment is also possible for the three-center integrals. However, the additional integration center gives rise to large multipole sums,\cite{Talman2007,Talman2011} making this approach computationally less attractive. 
The three-center integrals are therefore evaluated by numerical integration on a real-space grid. In the original FHI-aims implementation by Ren et al.,\cite{Ren2012} this integration is performed atom by atom, by summing the contributions from the grid points associated with each atomic center and accumulating the resulting partial integrals.

Although the three-center integrals exhibit a formal quadratic scaling within the RI-V framework, their large computational prefactor makes their evaluation a significant bottleneck for smaller systems, even in the low-scaling RPA approach considered here. To mitigate this bottleneck, we have developed a new integration scheme based on domain decomposition. In this approach, the full system grid is subdivided into smaller batches, which are distributed across message passing interface (MPI) tasks to balance the computational workload in terms of both grid points and integrals. The partial contributions obtained from the individual batches are then summed to assemble the full three-center integrals.

Once the three-center integrals have been assembled, only AO pairs $\mu\nu$ for which the corresponding AOs, $\phi_{\mu}(\mathbf{r})$ and $\phi_{\nu}(\mathbf{r})$, exhibit significant spatial overlap are retained. Treating these AO pairs as a compound index $\rho=\mu\nu$, the resulting matrices $\mathbf{B}$ and $\mathbf{V}$ have dimensions $N_{\mathrm{pairs}}\times N_{\mathrm{aux}}$ and $N_{\mathrm{aux}}\times N_{\mathrm{aux}}$, respectively, where $N_{\mathrm{pairs}}$ is the number of retained AO pairs and $N_{\mathrm{aux}}$ is the number of ABFs. This formulation allows the subsequent evaluation to be expressed as a matrix–matrix multiplication. A detailed description of the domain-decomposition scheme for evaluating the three-center integrals will be presented in a forthcoming publication.

\subsection{Efficient Evaluation of the Exact-Exchange Energy}\label{sec:exx_evaluation}

The RPA total energy requires the EXX energy evaluated with the KS orbitals, Eq.~\eqref{riv_hf}. Its evaluation requires the three-center quantities $B_{\mu\nu}^{P}$ of Eq.~\eqref{ovlp3_fn_symetric} to be transformed to the MO basis, $O_{pq}^{P}$ [Eq.~\eqref{ovlp3_fn_mo}], a step that is also central to the canonical RI-RPA evaluation of $\boldsymbol{\Pi}$. In general, $O_{pq}^{P}$ has dimension $N_{\mathrm{states}} \times N_{\mathrm{states}} \times N_{\mathrm{aux}}$, where $N_{\mathrm{states}}$ is the number of KS states, and its straightforward evaluation proceeds through a half-transformed intermediate of dimension $N_{\mathrm{bas}} \times N_{\mathrm{states}} \times N_{\mathrm{aux}}$. Since all dimensions grow linearly with system size $N$, both tensors require $\mathcal{O}(N^{3})$ memory, which becomes the limiting factor for large systems. We reduce this memory demand in two ways. First, the exchange energy only requires the occupied--occupied block $O_{ij}^{P}$, of dimension $N_{\mathrm{occ}} \times N_{\mathrm{occ}} \times N_{\mathrm{aux}}$, where $N_{\mathrm{occ}}$ is the number of occupied orbitals. Second, the transformation is performed in batches over the AO index $\mu$, and the contribution of each batch is accumulated directly into $O_{ij}^{P}$, so that the half-transformed intermediate is never stored. 
While these two measures reduce the memory demand, the scaling of the execution time remains unchanged. The contraction to evaluate the EXX energy, Eq.~\eqref{riv_hf}, scales only cubically, as $\mathcal{O}(N_{\mathrm{occ}}^2N_{\mathrm{aux}})$. More expensive is the preceding AO-to-MO transformation, Eq.~\eqref{ovlp3_fn_mo}, which scales as $\mathcal{O}(N_{\mathrm{occ}}^2N_{\mathrm{aux}}N_{\mathrm{pairs}})$. Since $N_{\mathrm{occ}}$, $N_{\mathrm{aux}}$, and $N_{\mathrm{pairs}}$ all grow linearly with system size, the evaluation of the EXX energy scales quartically, $\mathcal{O}(N^4)$. Our low-scaling algorithm addresses only the correlation energy, so the EXX retains the formal scaling of the canonical implementation. Its prefactor, however, is much smaller than that of the canonical RPA correlation energy, which requires the full transformation, scaling as $\mathcal{O}(N_{\mathrm{states}}^2N_{\mathrm{aux}}N_{\mathrm{pairs}})$, whereas the EXX requires only the occupied--occupied block.

\subsection{CPU and GPU Implementation}
The CPU parallelization of our code relies on MPI, mostly provided through library support.  
The dense matrix–matrix multiplications required to obtain the RI-V and RI-RS coefficients, the MO transformation and the polarizability $\boldsymbol{\Pi}(\mathrm{i}\tau)$ are performed with the ScaLAPACK library. Since $\mathbf{R}$ may be ill-conditioned, its inverse requires regularization. 
We compute the pseudo-inverses of both $\mathbf{V}$ and $\mathbf{R}$ from their eigendecompositions, discarding eigenvalues below a certain threshold (see Section~\ref{sec:computational_details}). The eigendecompositions are performed with the ELPA library,\cite{ELPA} which provides massively parallel eigensolvers.

The GPU acceleration of our implementation relies on three key components. First, the numerical integration of the three-center integrals is offloaded to the GPU using custom CUDA kernels developed in-house. Second, dense matrix–matrix multiplications required for the computation of the RI-RS coefficients and the polarizability are performed using the COSMA library\cite{cosma}, replacing the corresponding ScaLAPACK routines. Third, the pseudo-inversion of the matrices $\mathbf{V}$ and $\mathbf{R}$ is performed using the GPU-accelerated version of the ELPA library.\cite{ELPA_GPU}

\section{Computational Details }\label{sec:computational_details}
All calculations were performed with the FHI-aims code~\cite{abbott2026}. The input and output files of all calculations are available in the NOMAD database.\cite{nomadrepo}

\subsection{Functionals, Basis Sets, and Numerical Settings} 
We performed all RPA calculations using the Perdew-Burke-Ernzerhof (PBE)\cite{PBE_orig,PBE_orig_erratum} functional as  the starting point for the preceding DFT calculation. We used all-electron GTO and NAO basis sets. For the GTOs, we employed Dunning’s cc-pVXZ (X=D,T,Q) basis set.~\cite{Dunning1989} The cc-pVXZ family spans a wide range of basis-set sizes. For the first-row atoms C, N, and O, the number of basis functions increases from 14 (cc-pVDZ) to 30 (cc-pVTZ) and 55 (cc-pVQZ), and for hydrogen from 5 to 14 and 30, i.e., roughly doubling with each increase of the cardinal number. The auxiliary basis and the real-space grid grow along with the basis set; for cc-pVTZ, for example, $N_{\mathrm{aux}} \approx 3$--$4\,N_{\mathrm{bas}}$ and $N_k \approx 11$--$15\,N_{\mathrm{bas}}$, the ratios vary with the chemical species (see Table~S2 of the SI). For the NAOs, we used \textit{tier}1 and \textit{tier}2 basis sets with tight numerical settings.~\cite{blum2009} The NAO basis sets cover a similar range: \textit{tier}1 is comparable in size to a cc-pVDZ basis set, whereas \textit{tier}2 is a bit larger than cc-pVTZ.
The basis-set-specific atomic real-space grids $\{\mathbf{r}_k\}$  were generated from our active-learning workflow described in Section~\ref{sec:grid_generation}.

The time-frequency grids are obtained from the GreenX library\cite{Azizi2023}, from which we retrieve the imaginary frequency grid $\{\ima\omega\}$, the imaginary time grid $\{\ima\tau\}$ and the cosine transformation from imaginary time to imaginary frequency. If not stated otherwise, 12 minimax time/frequency points were used.
The pseudo-inversion thresholds for the Coulomb metric matrix $\mathbf{V}$ (Eq. \eqref{2c_ci_ao}) and matrix $\mathbf{R}$ (Eq. \eqref{eq:matrixR}) were set to $1.0\times10^{-4}$~a.u. and $1.0\times10^{-8}$~a.u., respectively.

\subsection{Total RPA and Atomization Energies}  
We performed canonical and low-scaling RPA calculations. 
The total RPA energies $E_t$ are defined as
\begin{equation}
    \begin{split} \label{etotal_rpas}
    E_{t}^{\text{canonical/low-scaling}} = &
    E_{\mathrm{gs}}^{\mathrm{PBE}}
    - E_{\mathrm{xc}}^{\mathrm{PBE}}
    + E_{x}^{\mathrm{HF}_{\mathrm{RI-V}}}
    \\& + E_{c}^{\text{canonical/low-scaling}} \, ,
    \end{split}
\end{equation}
where $E_{\mathrm{gs}}^{\mathrm{PBE}}$ is the total KS PBE energy, and $E_{x}^{\mathrm{HF}_{\mathrm{RI-V}}}$ denotes the HF exchange energy evaluated within the RI-V approximation.  $E_{c}$ is the RPA correlation energy obtained from either the canonical or low-scaling formulation. The KS-DFT exchange-correlation contribution $E_{\mathrm{xc}}^{\mathrm{PBE}}$ is subtracted to avoid double counting.

The total RPA energies were used to compute the atomization energies $\Delta E_{a}$ of a molecule or cluster as
\begin{equation}
    \Delta E_{a} = \sum_{\text{X}}n_{\text{X}}E_t(\text{X}) - E_t \label{eq:atomization_energy}
\end{equation}
where $E_t$ is the total energy of the molecule and $E_t(\text{X})$ denotes the total energy of an isolated atom of element X, and $n_{\text{X}}$ is the number of atoms of that element X in the molecule.
We used the atomization energies to benchmark the accuracy of our implementation and thus are interested in a purely numerical comparison of the canonical and low-scaling implementations. For atomization energies, the corrections for the basis set superposition error (BSSE) were therefore omitted.

\subsection{Reference RPA Calculations and Target Accuracy}
For the canonical RPA calculations, we used the RI-V based RPA implementation in FHI-aims~\cite{Ren2012}, which scales as $\mathcal{O}(N^4)$ and is summarized in Figure~S3 (SI). For consistency, the canonical calculations also employ minimax-frequency grids, which only use the frequency part of the grids $\{\ima\omega\}$ of GreenX. The settings for the functionals, primary and auxiliary basis sets as well as minimax grid size are the same as for the low-scaling calculations.

 In addition, we performed canonical calculations, where we replaced the coefficients $\left[A_{\mu\nu}^P\right]_{\text{RI-V}}$ (Eq.~\eqref{ovlp3fn_ao}) by $\left[A_{\mu\nu}^P\right]_{\text{RI-RS}}$ (Eq.~\eqref{ovlp3fn_ao_rirs}), while otherwise keeping the same $\mathcal{O}(N^4)$ scaling expressions. We refer to this as RI-RS based canonical RPA. 

 We set our target accuracy for the total energy $E_t$ of the low-scaling algorithm, relative to the canonical RI-V based approach, to 0.05~meV/electron. This value is motivated by our previous work~\cite{Delesma2024}, where we compared the conventional RI-V based canonical RPA to its RI-RS based canonical counterpart. In that study,\cite{Delesma2024} both methods agreed to within 0.05~meV/electron, with smaller deviations on average. Since the RI-RS coefficients are obtained by fitting to the RI-V ones, this is effectively the maximal error introduced by the RI-RS fit.

\subsection{Benchmark Systems} To benchmark the accuracy of our low-scaling implementation, we used the Thiel test set,~\cite{thielset} which comprises 28 small organic molecules containing C, N, O, and H atoms. The MP2/6-31G(d) geometries provided in Ref.~\citenum{thielset} were used for all benchmark calculations. 

\begin{figure}[t]
    \centering
    \includegraphics[width=1.0\linewidth]{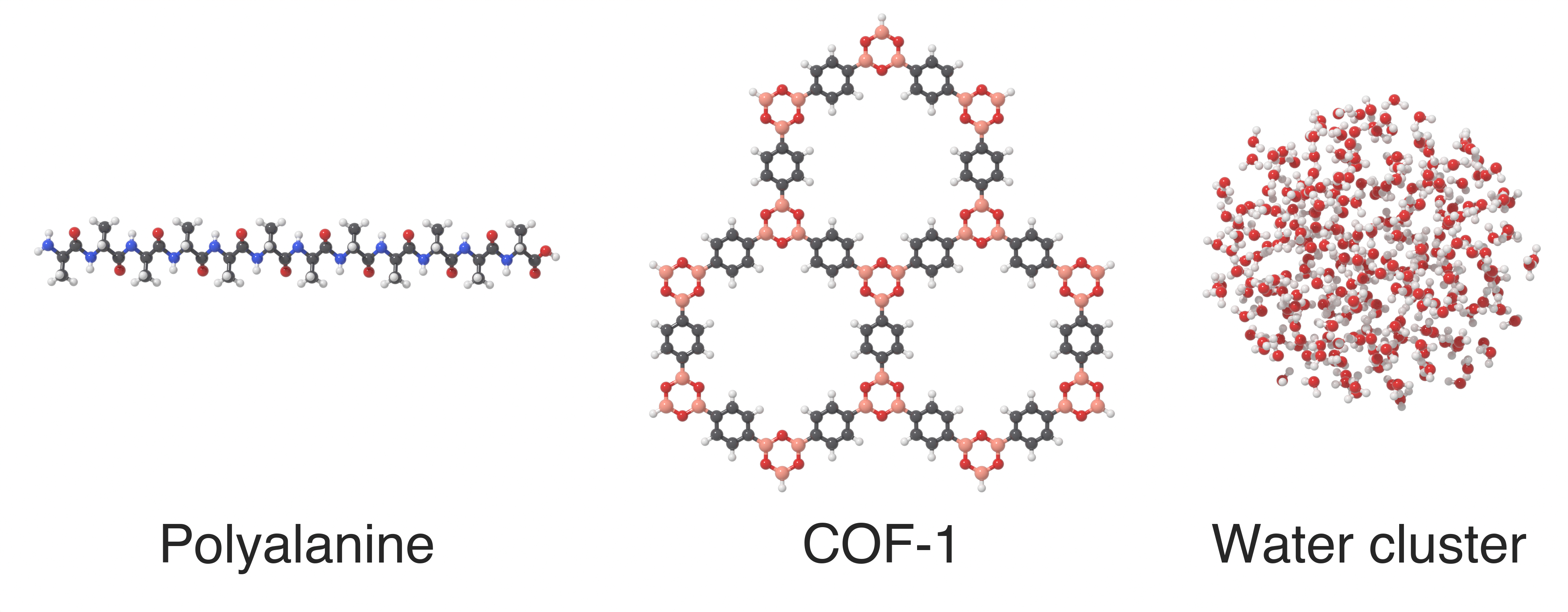}
    \caption{Example structures for the three benchmark systems: polyalanine chains (123-atom structure displayed), COF-1 flakes (237-atom structure displayed) and water clusters (1002-atom structure displayed).}
    \label{fig:bench_systems}
\end{figure}

Additionally, we performed both accuracy and performance benchmarks for large finite systems of different dimensionalities, including 1D chains, 2D flakes, and 3D clusters, see Figure~\ref{fig:bench_systems}. For the 1D case, we employed polyalanine chains, \ce{H-[NH-CH(CH3)-CO]_n-OH}, where $n$ denotes the number of repeating alanine units. The chains are idealized, unrelaxed model structures in the fully extended conformation, built by repeating a single alanine unit along the chain axis with uniform backbone bond lengths of 1.54~\AA{}. As a representative of a 2D system, we use  COF-1 flakes, which are composed of a network of covalently bonded boroxine and phenyl rings forming a network of hexagonal pores. The flakes were extracted from a single layer of the experimental COF-1 crystal structure.\cite{Cote2005} 
The dangling bonds at the edges of the flakes were saturated with hydrogen atoms. For 3D model systems we use water clusters of increasing size. The small clusters \ce{(H2O)10},  \ce{(H2O)20}, and \ce{(H2O)32} were taken from Ref.~\citenum{SpangbergErgo}. The clusters \ce{(H2O)68} and \ce{(H2O)142} were taken from Ref.~\citenum{Maurer2012}. The  \ce{(H2O)32} and \ce{(H2O)334} model systems were generated by carving spherical clusters from periodic liquid-water supercells of the CP2K benchmark suite~\cite{Kuhne2020}.

\subsubsection{COF-1 Bilayer Model Systems } 
COF-1 is a crystalline material composed of stacked periodic 2D layers. To model it, we construct a finite bilayer system by stacking two hydrogen-terminated COF-1 flakes on top of each other. We consider two model bilayer systems in order to assess finite size effects: a small model with a total of 204 atoms and a large model with 912 atoms. We note that the 912-atom model is the next-largest finite system that preserves the geometry of the COF-1 pores in the stacked system. Following Lukose~et al.~\cite{Lukose2011}, we choose an interlayer distance of 3.5~{\AA}.

Starting from the eclipsed geometry, in which two layers lie directly on top of each other, we generated a set of bilayer structures with different stacking by laterally shifting the second layer along the zigzag vertices of the hexagonal pores. In total, we generated 50 additional structures by increasing the lateral shift in steps of 0.2~\AA.

We computed the interaction energy dependent on the shift $s$ according to 
\begin{align}
    E_\mathrm{int}(s) &=
  \frac{E_\mathrm{tot} - 2(E_\mathrm{single}+\Delta E_{\mathrm{CP}}(s))}{N_{\mathrm{ov}}}\label{eq:eint} \\
  \Delta E_{\text{CP}}(s) &= E_\mathrm{ghost}(s) - E_\mathrm{single}
\end{align}
where $E_\mathrm{tot}$ is the total energy of the bilayer and $E_\mathrm{single}$ is the total energy of a single layer. $\Delta E_{\text{CP}}$ is the counterpoise (CP) correction for the BSSE,\cite{BoysBernardi1970} where $E_\mathrm{ghost}(s)$ is the energy of a single layer computed in the presence of the basis functions of the other layer, placed on ghost atoms that carry neither nuclear charge nor electrons. 
Because the overlap between finite layers decreases with increasing lateral shift, the interaction energy is normalized by the number of overlapping atoms $N_{\mathrm{ov}}$. Details on how $N_{\mathrm{ov}}$ is computed are given in Section~S4 of the SI. 

\subsection{Computing Resources}

The system-size scaling calculations were performed on up to 296 compute nodes on Noctua 2\cite{noctua2}, each equipped with AMD EPYC 7763 (Milan) CPUs and 230 GB of available RAM. Only 64 cores per node were used, so as to increase the memory available per MPI process. Reported core hours refer to the cores used. The strong scaling calculations were carried out on the JUWELS Cluster\cite{JUWELS} system on up to 1024 nodes, each equipped with Intel Xeon Platinum 8168 CPUs with two types of nodes: \textit{standard} with 96 GB of RAM and \textit{large-memory} with 192 GB of RAM. The CPU and CPU+GPU benchmark calculations were performed on JUPITER Booster\cite{JUPITER} using up to 16 nodes, each equipped with four NVIDIA GH200 Grace Hopper Superchips. To improve GPU utilization in  CPU+GPU calculations, the NVIDIA Multi-Process Service (MPS) was used to allow efficient sharing of the GPU among multiple MPI processes.

\section{Results and Discussion}\label{sec:results}

\subsection{Accuracy of the Low-Scaling Implementation}\label{sec:accuracy}

\subsubsection{Convergence of the Minimax Time-Frequency Grids}\label{sec:minimax_convergence}

\begin{figure}[t!]
    \centering
    \includegraphics[width=\linewidth]{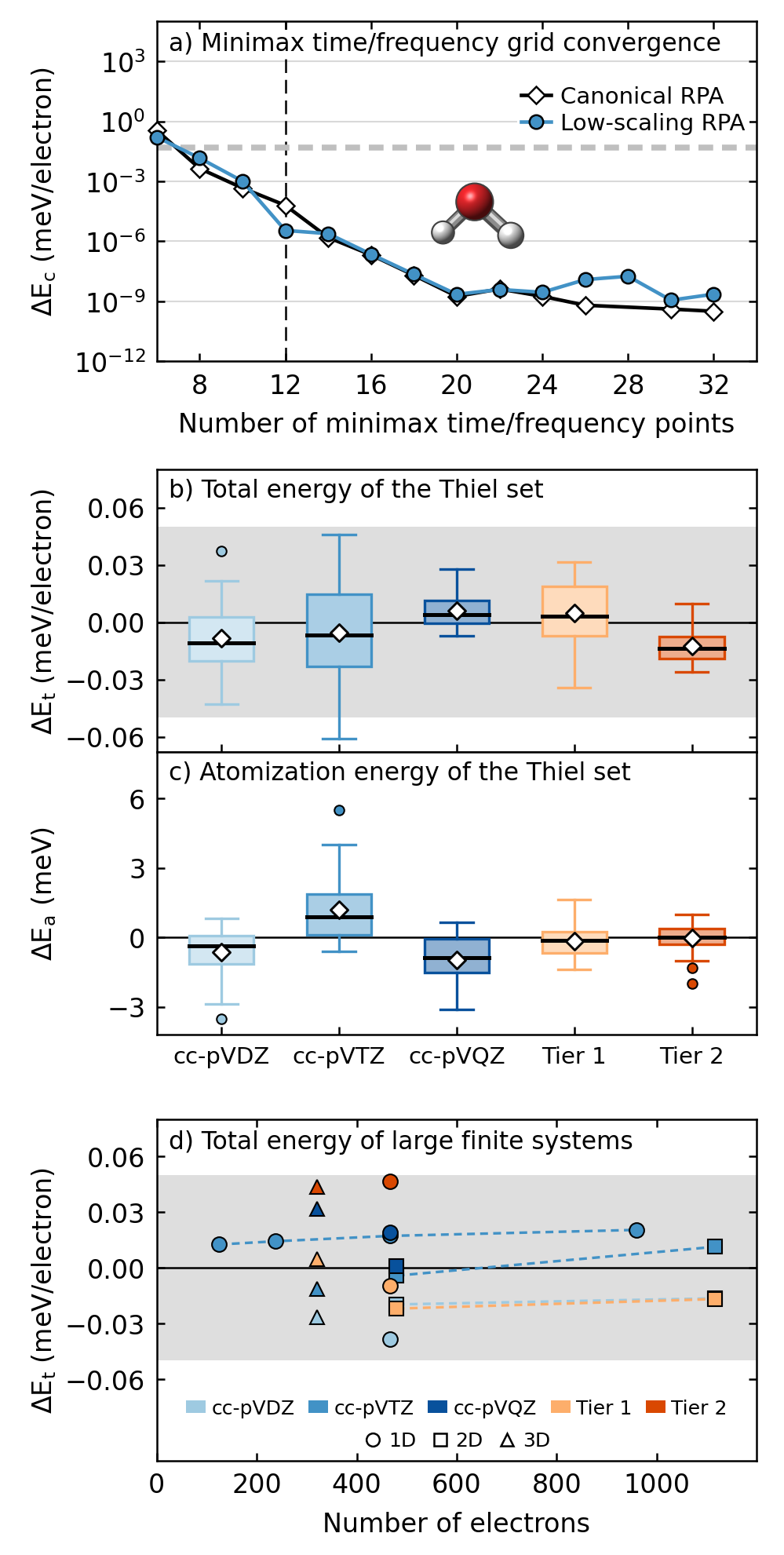} \caption{(a) Convergence of the RPA correlation energy of \ce{H2O} (cc-pVTZ) with the number of minimax time/frequency points $N_{\mathrm{minimax}}$, for the canonical and the low-scaling RPA. $\Delta E_\mathrm{c} = |E_\mathrm{c}(N_{\mathrm{minimax}}) - E_\mathrm{c}(34)|$. Black dashed line: 12 points used in this work. (b) Total energy error and (c) Atomization energy error for the Thiel set. Boxes: 25th--75th percentiles; black line: median; whiskers: 1.5~$\times$~interquartile~range (IQR); dots: outliers; diamonds: mean signed errors. (d) $\Delta E_t$ for large finite systems with respect to the number of electrons: polyalanine (1D, $\circ$, 33--253 atoms), COF-1 (2D, $\square$, 102 and 237 atoms) and \ce{(H2O)32} (3D, $\triangle$, 96 atoms). Gray dashed line in (a) and gray area in (b) and (c): target accuracy $\pm 0.05$~meV/electron}.
    \label{fig:Thiel_set_energies}
\end{figure}

Our low-scaling algorithm relies on minimax time-frequency grids, which introduce the grid size as a convergence parameter. We illustrate the convergence for an isolated \ce{H2O} molecule with the cc-pVTZ basis set. 
Figure~\ref{fig:Thiel_set_energies}a shows the convergence of the RPA correlation energy $E_c$ with respect to the number of minimax points $N_{\mathrm{minimax}}$ for the RI-V based canonical and our low-scaling RPA, with each method referenced to its own 34-point result. Because only $E_\mathrm{c}$ depends on the minimax time/frequency grid, $\Delta E_\mathrm{c}$ is also the minimax-grid error of the total RPA energy. We find that the canonical and low-scaling RPA converge equally fast, both reaching errors of $10^{-9}$ to $10^{-8}$ meV/electron for $N_{\text{minimax}} > 18$.

Figure~\ref{fig:Thiel_set_energies}a measures only the internal convergence of each method and we rely on our previous work\cite{Minimax_prb} for the absolute accuracy of the grids. In Ref.~\citenum{Minimax_prb} we benchmarked minimax grids against a modified Gauss-Legendre grid with 200 points for canonical RPA: minimax grids with 10 points deviated by at most 0.01~meV/electron and minimax grids with 20 points by less than $10^{-6}$~meV/electron (see also Figure~S6 in the SI).  For canonical RPA, the 34-point reference is therefore effectively exact, and the deviations in Figure~\ref{fig:Thiel_set_energies}a can be read as absolute grid errors. Being a space-time method, the low-scaling algorithm additionally relies on the imaginary-time grid and the cosine transformation, which the canonical RPA  benchmark in Ref.~\citenum{Minimax_prb} does not probe. However, low-scaling RPA converges at the same rate and to the same level as the canonical method, this indicates that these additional grid errors vanish equally fast, which is confirmed by the error analysis of low-scaling RPA discussed in Section~\ref{sec:thiel_accuracy}.

With 12 points, the time/frequency grid error of both methods is below $10^{-4}$~meV/electron. To put this into perspective, the error introduced by RI-V is approximately 0.005~meV/electron, as we showed for MP2 correlation energies in Ref.~\citenum{Delesma2024}, by comparison to RI-free results. The RI-V error for RPA is expected to be similar. Furthermore, our target accuracy is set to 0.05~meV/electron (gray line in Figure~\ref{fig:Thiel_set_energies}a). The 12-point grid error is thus well below both. We therefore use 12 minimax points in all calculations of this work, which renders the minimax-grid error negligible when comparing the low-scaling and canonical total energies.

\subsubsection{Thiel Set}\label{sec:thiel_accuracy}

Figure~\ref{fig:Thiel_set_energies}b shows the distribution of the total-energy error per electron, $\Delta E_t$, over the 28 molecules of the Thiel set. For all basis sets the mean errors (MEs) are below 0.013~meV/electron in magnitude, the MAEs below 0.023~meV/electron and the maximum absolute errors (MaxAEs) at most 0.061~meV/electron. Only one of the 140 values, benzene with cc-pVTZ ($-0.061$~meV/electron), lies outside the target of 0.05~meV/electron. The distributions are centered close to zero. The largest offset, for \textit{tier}2 (ME $-0.013$~meV/electron), is a small systematic overbinding, four times smaller than the target. As shown in Figure~S7 of the SI, the per-electron error also shows no systematic dependence on the system size.

\begin{table}[t]
    \fontsize{10}{12}\selectfont
    \centering
    \caption{Mean error (ME), mean absolute error (MAE), and maximum absolute error (MaxAE) of the total RPA energies and the atomization energies obtained with the low-scaling implementation, referenced to the canonical RPA results. For total energies, errors are reported in meV per electron; for atomization energies, errors are reported in meV. The total energy errors are defined as $E_t^{\textnormal{low-scaling}}-E_t^{\textnormal{canonical}}$.}
    \begin{tabular}{lccccc}
    \multicolumn{6}{c}{Total RPA energy} \\ \hline
    & \multicolumn{3}{c}{GTOs (cc-pVXZ)} &  \multicolumn{2}{c}{NAOs} \\ \cline{2-4} \cline{5-6}
	&	X=D & X=T	&	X=Q	&	 \textit{tier}1	&	\textit{tier}2 \\ \hline
ME	&	-0.008 & -0.005	&	0.006	&	 0.005	&	-0.013 \\
MAE	&	\ 0.016 & \ 0.022	&	0.008	&	 0.014	&	\ 0.014 \\ 
MaxAE	&	\ 0.043 & \ 0.061	&	0.028	& 	0.034	&	\ 0.026 \\ \hline
& & & & & \\
\multicolumn{6}{c}{Atomization energy} \\ \hline
& \multicolumn{3}{c}{GTOs (cc-pVXZ)} & \multicolumn{2}{c}{NAOs} \\ \cline{2-4} \cline{5-6}
	&	X=D & X=T	&	X=Q	&	 \textit{tier}1	&	\textit{tier}2 \\ \hline
ME	& -0.646 &	\ 1.183	&	-0.964	& 	-0.167	&	-0.033	\\
MAE	& \ 0.851 &	\ 1.298	&	\ 1.060	& 	\ 0.568	&	\ 0.488	\\
MaxAE	&\ 3.525 &	\ 5.503	&	\ 3.126	& 	\ 1.632	&	\ 1.990
\\ \hline
    \end{tabular}
    \label{tab:Thiel_set_energies}
\end{table}

For the atomization energies we obtain MAEs between 0.49 and 1.30~meV and MaxAEs below 5.6~meV. The NAO basis sets give the narrowest, zero-centered distributions, with MAEs below 0.6~meV and MaxAEs below 2~meV. For the GTO basis sets, the distributions are slightly shifted, toward negative errors for cc-pVDZ and cc-pVQZ and toward positive errors for cc-pVTZ, but the shift is below 1.2~meV in all cases and shows no systematic trend with the basis-set size. The few outliers correspond mainly to naphthalene.  All these deviations are negligible compared with the basis-set incompleteness of the underlying RPA calculations: the canonical atomization energies change by 248~meV on average (up to 0.79~eV, for naphthalene) from cc-pVTZ to cc-pVQZ. Even the largest deviation, 5.5~meV, is about eight times smaller than chemical accuracy (1~kcal/mol $\approx$ 43~meV).

To identify the origin of the deviations between low-scaling and canonical RPA energies, we compare both the RI-RS based canonical RPA (Figure~S5a in the SI) and our low-scaling implementation (Figure~S5b in the SI) with the RI-V based canonical reference at the cc-pVTZ level. 
All calculations use the same real-space and minimax grids and share the same EXX energy, i.e., the differences arise from $E_\mathrm{c}$ only. The two error distributions are visually indistinguishable, which the MAEs confirm. The canonical RI-RS and low-scaling energies deviate from the canonical RI-V reference by $0.0222$ and 0.0223~meV/electron, respectively, while the MAE between the two is only $2\times10^{-4}$~meV/electron (Table~S4). The deviations therefore originate almost entirely from the RI-RS approximation, not from the space-time formulation or the minimax grids, in line with our results for the \ce{H2O} molecule
(Figure~\ref{fig:Thiel_set_energies}a).

\subsubsection{Large Finite Systems}

Figure~\ref{fig:Thiel_set_energies}d extends the comparison to large finite systems: 1D polyalanine chains (33--253 atoms), 2D COF-1 flakes (102 and 237 atoms) and the 3D water cluster \ce{(H2O)32} (96 atoms), with up to 1116 electrons.
For the GTO basis sets and \textit{tier}1, all deviations are within $\pm$0.039~meV/electron, comfortably below the target of 0.05~meV/electron. The deviation per electron changes little with system size. For polyalanine in cc-pVTZ, it is 0.013~meV/electron for 33 atoms (124 electrons) and 0.020~meV/electron for 253 atoms (960 electrons). For COF-1, the deviations of the 237-atom system ($-0.017$ to $+0.011$~meV/electron) are similar to those of the 102-atom system ($-0.022$ to $+0.004$~meV/electron). \textit{tier}2 gives the largest deviations, $+0.047$ (1D) and $+0.044$~meV/electron (3D), which are nonetheless still within the target.

The low-scaling implementation therefore reproduces canonical RPA total and atomization energies with negligible loss of accuracy for all basis sets tested, from small molecules to large chains, flakes and clusters of about 253 atoms.

\subsection{Performance of the Low-Scaling Algorithm}\label{sec:performance}

\subsubsection{Scaling with System Size}\label{sec:scaling_system_size}

\begin{figure*}[ht!]
    \centering
    \includegraphics[width=1.0\linewidth]{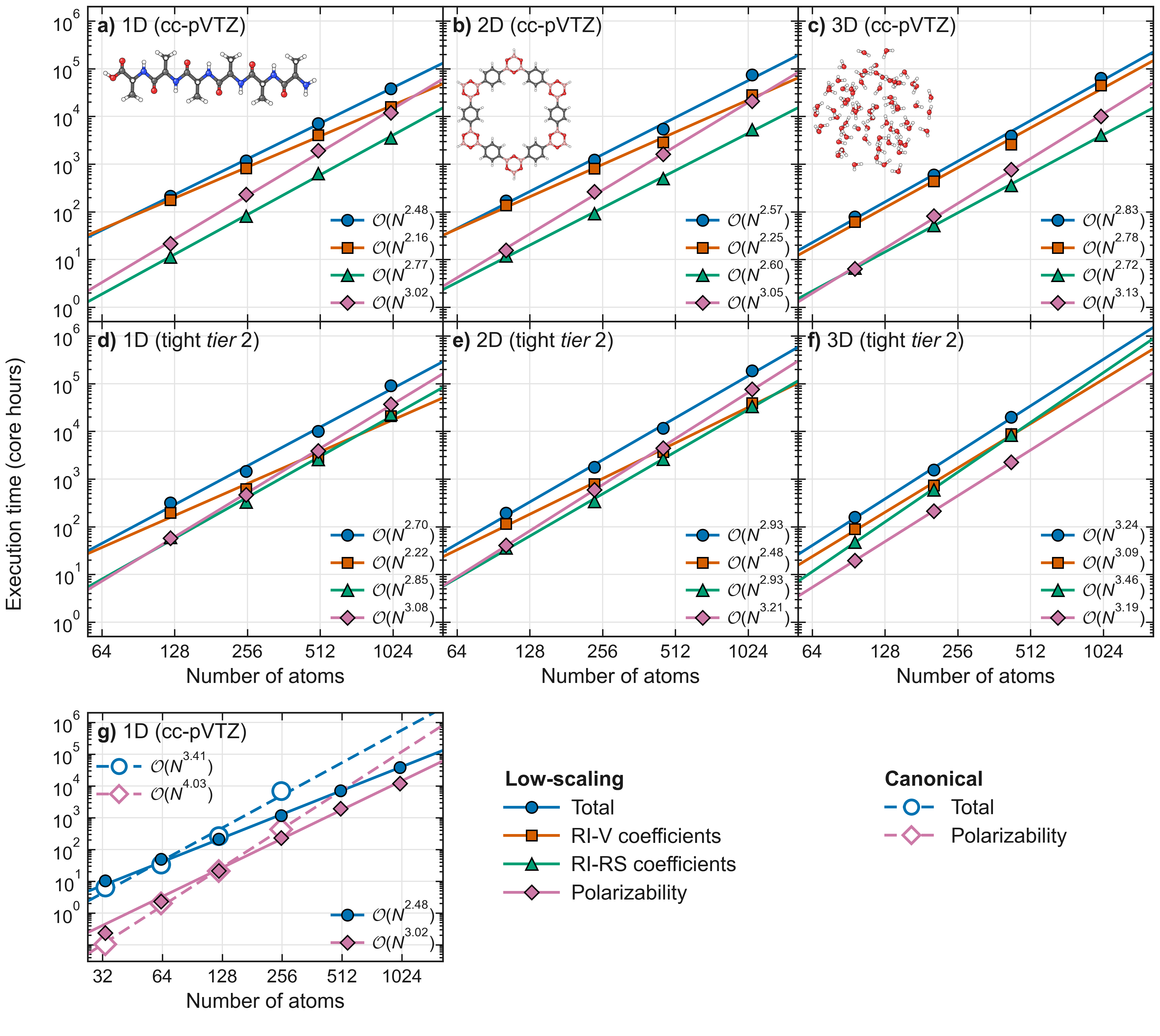}
    \caption{Computational cost of the low-scaling RPA calculations as a function of the number of atoms, for the 1D, 2D and 3D model systems with the cc-pVTZ (a–c) and \textit{tier}2 (d–f) basis sets. For the 1D system and the cc-pVTZ basis set also the cost of the canonical implementation is shown (g).  Small example structures in the plot show the model systems: a 63-atom polyalanine chain (1D), a 102-atom COF-1 flake (2D) and a 204-atom water cluster (3D). Execution times are given in core hours. Each panel shows the total time and its three main components: computing the RI-V coefficients, computing the RI-RS coefficients, and evaluating the polarizability. Symbols are measured timings. The lines are least-squares fits of log T against log N, extended over the whole plotted range, and the fitted scaling exponents are given in each panel.}
    \label{fig:all_systems_total}
\end{figure*}

Figure~\ref{fig:all_systems_total} shows the execution time of the low-scaling RPA implementation with respect to the number of atoms for the 1D, 2D, and 3D model systems. In Figure~\ref{fig:all_systems_total}a--c we benchmarked, for the cc-pVTZ basis set, systems in the range from about 100 to over 1000 atoms. For this basis set and the 1D model systems, we also show the execution time of the canonical implementation in  Figure~\ref{fig:all_systems_total}g. Figure~\ref{fig:all_systems_total}d--f shows the corresponding results for the \textit{tier}2 basis set, where the water clusters extend only up to 426 atoms. Nevertheless, the \textit{tier}2 set includes the largest RPA calculation of this work, a 1062-atom COF-1 flake with 34,074 basis functions. 

We report the total execution time, which includes the preceding DFT calculation, the EXX energy, and the RPA correlation energy. The three most expensive steps of the RPA correlation energy are also shown separately: the calculation of the RI-V coefficients, Eq.~\eqref{ovlp3_fn_symetric}, the calculation of the RI-RS coefficients, Eq.~\eqref{eq:m_coeff}, and the evaluation of the polarizability, Eq.~\eqref{pi_def_general}. The complete breakdown of the timings is given in Tables~S11 and S12 of the SI. In the following, we first discuss the scaling of the low-scaling RPA with the cc-pVTZ basis set, then with the \textit{tier}2 basis set, and finally compare the scaling of the low-scaling RPA with that of the canonical RPA implementation.

For the cc-pVTZ basis set benchmark of the low-scaling RPA in Figure~\ref{fig:all_systems_total}a--c, the scaling exponents of the total execution time are sub-cubic for all systems. They increase slightly from 1D systems to 3D systems, from 2.48 to 2.83. The highest-scaling step is the polarizability, with stable scaling exponents across the benchmark systems of every dimensionality, ranging from 3.02 to 3.13. The cubic scaling stems from two steps in the polarizability evaluation: the computation of the Green's function, Eq.~\eqref{eq_mo_green}, and the matrix-matrix multiplication in Eq.~\eqref{pi_def_general}. The former scales as $N_k^2N_{\mathrm{bas}}$ and the latter as $N_k^2N_{\mathrm{aux}}$, where $N_k$ is the number of RI-RS grid points, $N_{\mathrm{bas}}$ the number of basis functions, and $N_{\mathrm{aux}}$ the number of ABFs. All three scale linearly with the number of atoms, hence the cubic scaling. Despite this, the polarizability is never the dominant computational step in the total execution time at the cc-pVTZ level. This can be attributed to the efficient matrix-matrix multiplications, which make the prefactor of that step small. The evaluation of the RI-RS coefficients is even less expensive and the cheapest step overall, with scaling exponents ranging from 2.60 to 2.77. Its cost stems mainly from the cubic scaling of the inversion of the Gram matrix $R_{kk'}$ in Eq.~\eqref{eq:m_coeff}.

The evaluation of the RI-V coefficients dominates the total execution time for the cc-pVTZ basis set, with scaling exponents ranging from 2.16 to 2.78. The high prefactor is due to the numerical evaluation of the three-center integrals $(\mu\nu|P)$ in Eq.~\eqref{3c_ci_ao}. The reason for the increased scaling from 1D to 3D systems is that the basis-function pairs $\mu\nu$ become sparse earlier in 1D systems than in 2D or 3D systems, because of the increased number of neighboring atoms in higher-dimensional systems. The increasing scaling of the RI-V coefficients is also the reason for the increasing scaling of the total execution time from 1D to 3D systems.

In Figure~\ref{fig:all_systems_total}d--f, we show the scaling of the low-scaling RPA with the \textit{tier}2 basis set. Overall, the execution time is higher than for the cc-pVTZ basis set, which is expected due to the larger number of basis functions; for example, a carbon atom has 39 basis functions in \textit{tier}2 compared to 30 in cc-pVTZ. In the 1D and 2D systems, the polarizability surpasses the RI-V coefficients in execution time, and the crossover is at about 350 atoms for both systems. We attribute the earlier crossover compared to the cc-pVTZ basis set to a lower prefactor in the evaluation of the RI-V three-center integrals because NAO basis functions are more localized than GTO basis functions, which reduces the number of non-zero three-center integrals. With the polarizability as the dominant step, the scaling of the total execution time is now higher than for the cc-pVTZ basis set, with exponents of 2.70 to 3.24. For the water clusters, we note an increased scaling of the RI-RS coefficients with an exponent of 3.46. We attribute this to the construction of the matrix $S_{kP}$, Eq.~\eqref{eq:codens_times_coeff}, which relies on the sparsity of the basis functions, which is mostly absent in the water clusters. Therefore, the on-the-fly generation of the codensity $D_{\mu\nu}^k$ is less efficient, and the scaling of the RI-RS coefficients increases. 

We note that the formal cubic scaling, which is confirmed in our measurements, holds strictly only for the computation of the correlation energy. Our total timings also include the EXX, which is evaluated with standard RI-V expressions and scales quartically (Section~\ref{sec:exx_evaluation}). However, the EXX has a small prefactor: in the largest cc-pVTZ calculations of this work, it accounts for 16\%, 25\% and 6\% of the total execution time of the 1D, 2D and 3D systems, respectively (Table~S11 of the SI). Extrapolating the power-law fits of Table~S11, it becomes the most expensive step at about 1700 atoms for the 1D systems, at about 1200 atoms for the 2D systems, and only beyond about 4000 atoms for the 3D systems, that is well beyond the system sizes considered here.

Figure~\ref{fig:all_systems_total}g shows the scaling of the canonical and low-scaling RPA implementations for the 1D systems with the cc-pVTZ basis set. The scaling exponent of the canonical polarizability is 4.03, in line with the quartic scaling expected for the canonical implementation\cite{Ren2012} (see also Step~5 of the flowchart of the canonical algorithm in Figure~S3 of the SI). The evaluation of the polarizability in the low-scaling algorithm becomes faster than the canonical one at about 130 atoms. Interestingly, the crossover in the total execution time occurs much earlier, at about 70 atoms. This is due to the RI-V coefficients: for the correlation energy, the low-scaling code needs them only in the AO basis, $B_{\mu\nu}^P$, Eq.~\eqref{ovlp3_fn_symetric}, whereas the canonical code needs them in the MO basis, $O_{pq}^P$, Eq.~\eqref{ovlp3_fn_mo}. The transformation from the AO to the MO basis scales quartically, as $N_{\mathrm{states}}^2N_{\mathrm{aux}}N_{\mathrm{pairs}}$, where $N_{\mathrm{states}}$ is the number of MOs and $N_{\mathrm{pairs}}$ is the number of overlapping basis-function pairs $\mu\nu$. The low-scaling implementation avoids this step. It needs the RI-V coefficients in the MO basis only for the evaluation of the EXX, and there only for the occupied states, whose number is much smaller than the total number of states. 

The crossover between the low-scaling and the canonical implementation at about 70 atoms is lower than the crossover points reported for other low-scaling implementations of the space-time method. For the sparsity-based low-scaling $GW$ algorithm in CP2K, the total execution time falls below that of the canonical implementation between 100 and 200 atoms for quasi-1D graphene nanoribbons\cite{Wilhelm2018} and at about 300 atoms for 2D phosphorene nanosheets with a diffuse basis set.\cite{Wilhelm2021}

Our low-scaling RPA implementation scales quadratically in memory with the number of atoms. The memory bottleneck is the storage of the RI-V coefficients in the AO basis, which scales as $N_{\mathrm{pairs}}N_{\mathrm{aux}}$. Both factors grow linearly with system size, resulting in quadratic scaling overall. The memory bottleneck for the canonical algorithm is the storage of the RI coefficients in the MO basis, which scales as $N_{\mathrm{states}}^2N_{\mathrm{aux}}$. The MOs are delocalized and their number scales linearly with system size, hence the cubic scaling. The memory requirements for the low-scaling RPA therefore grow more slowly with system size. Due to the combined effects of the memory and time scaling, the canonical implementation is limited to about 250 atoms, whereas the low-scaling implementation can be used for systems containing more than a thousand atoms.

\subsubsection{Strong Scaling with Number of Cores}
\begin{figure}[ht!]
    \centering
     \includegraphics[width=\linewidth]{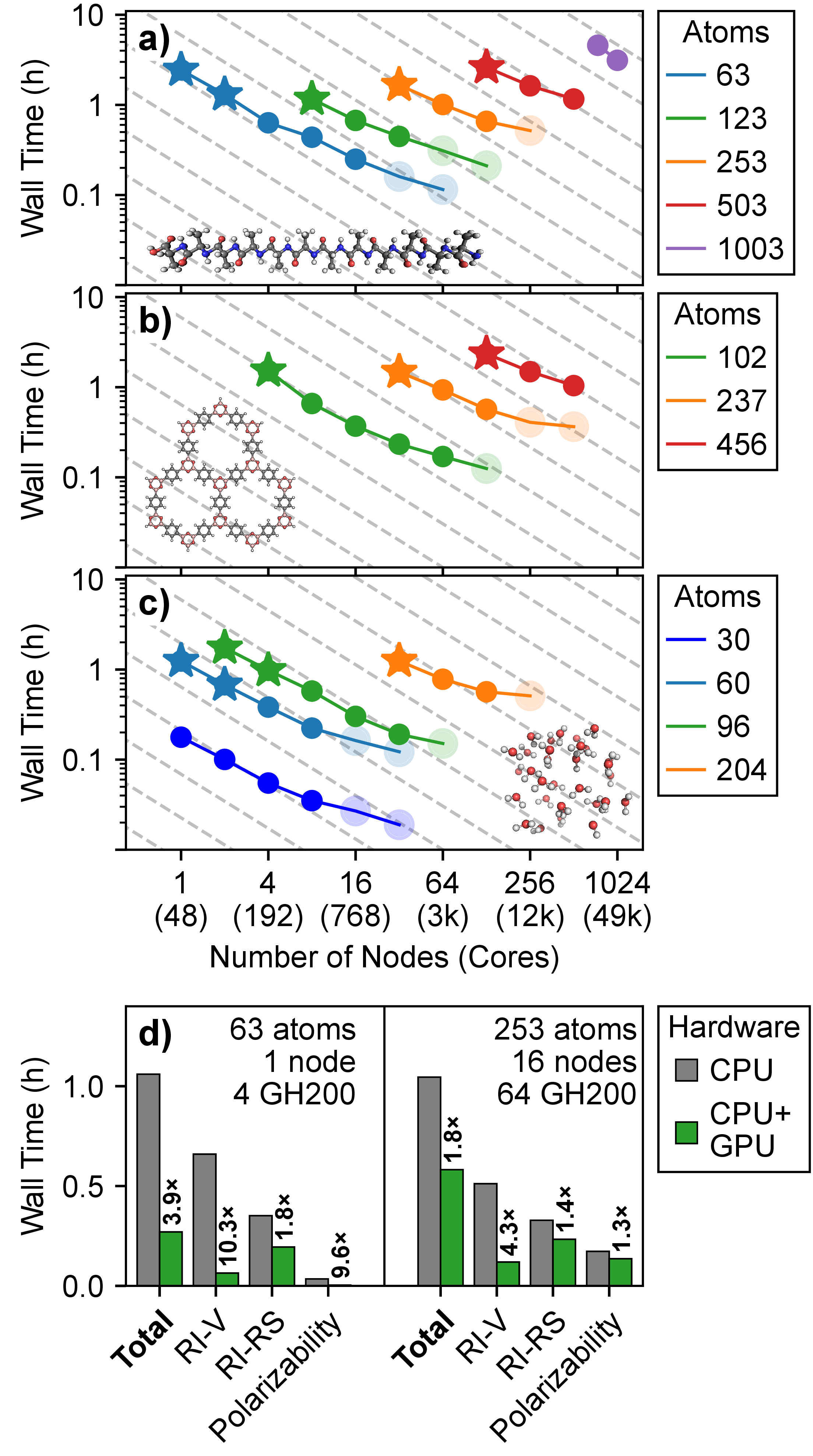}
     \caption{(a--c) Strong scaling of the low-scaling RPA method with a \textit{tier}2 basis on (a) 1D, (b) 2D, and (c) 3D model systems. The wall time (h) represents the total time of the calculation. Gray dashed lines indicate ideal strong scaling. Stars denote calculations performed on \textit{large-memory} nodes, while circles indicate calculations on \textit{standard} nodes. Transparent circles correspond to calculations with a parallel efficiency below 50\%. (d) GPU acceleration of every major step in the low-scaling RPA tested on JUPITER Booster for polyalanine chains with 63 and 253 atoms. Gray bars denote CPU-only calculations and green bars indicate that GPUs were used in addition.}\label{fig:strong_scaling}
\end{figure}

The strong scaling of the low-scaling method is shown in Figure~\ref{fig:strong_scaling} for the 1D, 2D, and 3D model systems. As in the previous section, the reported total wall time of a calculation includes every step in the RPA calculation: the DFT step, the RI-V and RI-RS coefficients, and the RPA correlation energy step. For every system, we start with the minimal number of nodes that is required to fit the calculation in memory. \textit{Large-memory} nodes with 192~GB RAM were needed only for the smallest node counts of some systems, where the memory demand per node is highest. These are denoted by a star in the plot. All other calculations were performed on nodes with only 96~GB RAM. Ideal scaling is indicated by gray dashed lines in the plot. Calculations with less than 50\% parallel efficiency $\varepsilon$, compared to the calculation on the minimal number of nodes, are denoted by a transparent circle. The parallel efficiency $\varepsilon = p_0T_0/(p_nT_n)$ can be obtained from the number of nodes $p_0$ and wall time $T_0$ in the minimal configuration and the number of nodes $p_n$ and wall time $T_n$ when more nodes are used. In the following, we will discuss the strong scaling of every class of benchmark systems, from 1D to 3D molecular clusters.

Figure~\ref{fig:strong_scaling}a shows the strong scaling of the 1D model systems with 63 to 1003 atoms. The parallel efficiency is high for small and large systems. For the 63-atom chain, it stays above 50\% from 1 node (48 cores) up to 16 nodes (768 cores). For the chains with 123, 253, and 503 atoms, the number of nodes can be quadrupled from the minimal configuration, to 32, 128, and 512 nodes, respectively, with parallel efficiencies between 56\% and 65\%. For the largest chain with 1003 atoms, we demonstrate strong scaling up to 1024 nodes (49,152 cores). Increasing the number of nodes from 750 (36,000 cores) to 1024, almost half of the \textit{standard} nodes of the JUWELS Cluster, reduces the wall time from 4.6 to 3.1 hours, which corresponds to a parallel efficiency of around 100\%.

The minimal number of nodes of each system is set by its memory requirement. The 63-atom chain fits into the 192~GB of a single \textit{large-memory} node, whereas the 1003-atom chain requires 750 \textit{standard} nodes with a combined memory of 72~TB. The memory is dominated by the storage of the RI-V coefficients and grows quadratically with the system size, as discussed in Section~\ref{sec:scaling_system_size}. This is directly visible in the minimal configurations: each doubling of the chain length, from 123 to 253 to 503 atoms, quadruples the minimal number of \textit{large-memory} nodes, from 8 to 32 to 128. However, the nodes are not needed for their memory alone: adding nodes beyond the minimal configuration still reduces the wall time with high parallel efficiency.

The strong scaling of the 2D and 3D model systems is shown in Figures~\ref{fig:strong_scaling}b and \ref{fig:strong_scaling}c, respectively. Having already established strong scaling up to 1003 atoms for the 1D systems, we limited the 2D and 3D benchmarks to smaller system sizes to avoid redundant computational cost. The 2D flakes range from 102 to 456 atoms, and the 3D water clusters from 30 to 204 atoms. As observed for the 1D chains, strong scaling above 50\% efficiency is retained for every system up to at least four times the minimal node configuration. For the 102-atom flake and the 96-atom water cluster, the parallel efficiency even stays above 50\% up to 16 times the minimal number of nodes, that is, from 4 to 64 nodes and from 2 to 32 nodes, respectively. 1D, 2D, and 3D systems of similar size, e.g., those with 200--250 atoms (orange lines), take approximately the same wall time on the same number of nodes. For all systems considered, the wall time remains below five hours, even for the largest 1D system of 1003 atoms.

\subsubsection{GPU Acceleration\label{subsection:gpu}}

Figure~\ref{fig:strong_scaling}d shows the GPU acceleration of the low-scaling RPA method for the polyalanine chains with 63 and 253 atoms. It compares the wall time of calculations that use only CPUs (gray bars) with that of calculations that use CPUs and GPUs (green bars). As in Section~\ref{sec:scaling_system_size}, we show the total time and separately the three most expensive steps of the RPA correlation energy: the calculation of the RI-V coefficients, the calculation of the RI-RS coefficients, and the evaluation of the polarizability. The total again includes the DFT calculation, which is not shown separately. 

We first consider the 63-atom chain, which was calculated on a single node with four GPUs (left-hand side of Figure~\ref{fig:strong_scaling}d). Here, the GPUs reduce the total wall time by a factor of 3.9. The largest speed-up, by a factor of 10.3, is obtained for the RI-V coefficients, Eq.~\eqref{ovlp3_fn_symetric}, which are the most expensive step of the CPU-only calculation. This step is dominated by the numerical integration of the three-center integrals $(\mu\nu|P)$, Eq.~\eqref{3c_ci_ao}, with the domain-decomposition scheme, which was ported to GPUs with custom CUDA kernels following strategies from Ref.~\citenum{nics2025}. The polarizability is accelerated by a similar factor of 9.6. For this system, its cost is dominated by the dense matrix-matrix multiplications in Eq.~\eqref{pi_def_general}, which are offloaded to the GPUs with the COSMA library.\cite{cosma} The RI-RS coefficients, Eq.~\eqref{eq:m_coeff}, are accelerated by a factor of only 1.8. In this step, only the pseudo-inversion of $\mathbf{R}$ with the ELPA library\cite{ELPA_GPU} and the multiplication $\mathbf{M}=\mathbf{R}^{-1}\mathbf{S}$ run on the GPUs, whereas the sparse construction of the matrices $\mathbf{R}$, Eq.~\eqref{eq:matrixR}, and $\mathbf{S}$, Eq.~\eqref{eq:codens_times_coeff}, is performed on the CPUs. To accelerate this part as well, custom CUDA kernels would be needed for the sparse construction, which we plan to implement in the future.

For the 253-atom chain, calculated on 16 nodes with 64 GPUs, the GPU speed-up of the total wall time is still substantial, with a factor of 1.8, but smaller than for the 63-atom chain. The speed-up of the RI-V coefficients decreases to 4.3, which reflects the increasing contribution of inter-node communication in the multiplication of the two- and three-center integrals, Eq.~\eqref{ovlp3_fn_symetric}. The speed-ups of the RI-RS coefficients and the polarizability decrease to 1.4 and 1.3, respectively. For the polarizability, one likely reason is that the matrix-matrix multiplications with COSMA become less efficient in multi-node calculations. In addition, the construction of the Green's functions on the real-space grid, Eq.~\eqref{eq_mo_green}, which is not GPU-accelerated, accounts for a larger share of the step than for the smaller system. Here, too, custom CUDA kernels would be needed to port the construction of the Green's functions to GPUs, which we plan to implement in the future.

\section{Application to the Interlayer Interaction Energies of COF-1}\label{sec:showcase}

\begin{figure*}[t!]
    \centering
    \includegraphics[width=1.0\linewidth]{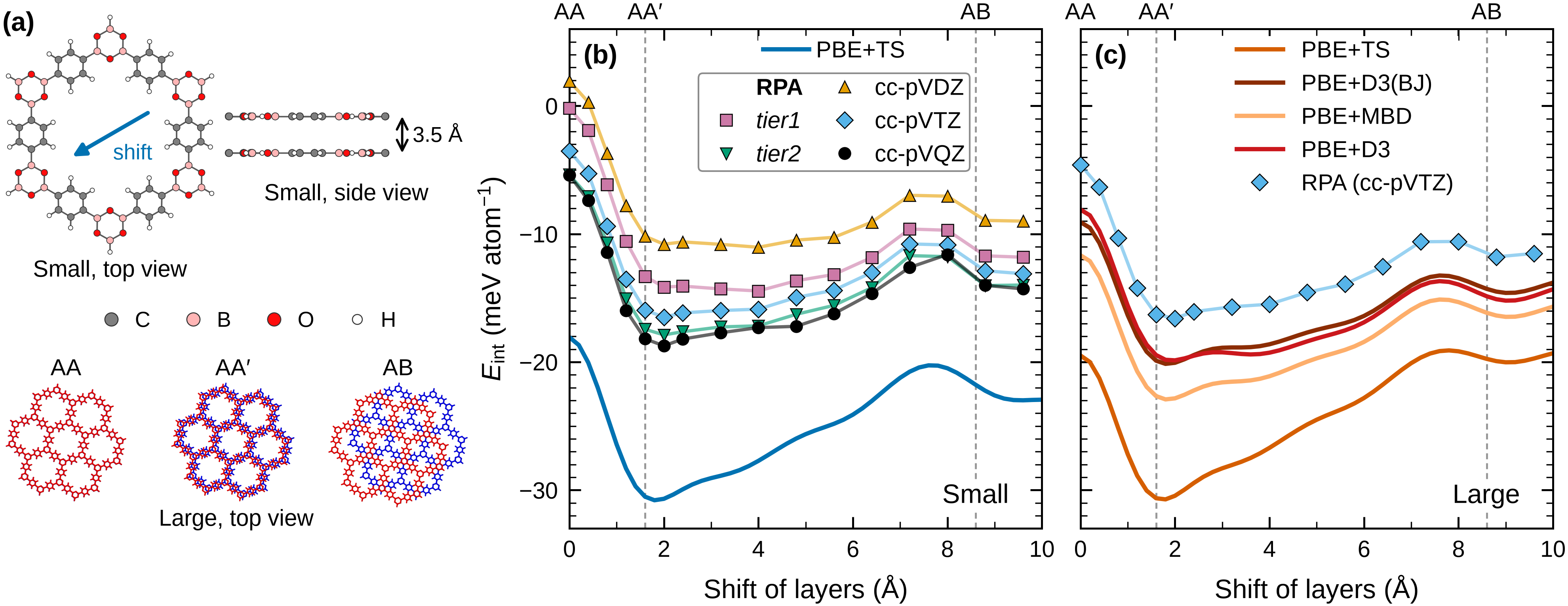}
    \caption{Finite COF-1 bilayer models and interlayer interaction energies along the shift coordinate $s$. (a) Small model (102 atoms per layer), top and side view, and large model (456 atoms per layer) in the AA, AA$'$ and AB stackings (upper layer red, lower layer blue); the arrow indicates the shift direction. (b) Small model: PBE+TS and RPA@PBE with five basis sets. (c) Large model: PBE+TS, PBE+D3, PBE+D3(BJ), PBE+MBD and RPA@PBE/cc-pVTZ. $E_{\mathrm{int}}$ is given in meV per overlapping atom; RPA energies are CP-corrected. The lines connecting the RPA points serve only as guides to the eye. Dashed lines mark the AA$'$ ($s = 1.6$~\AA{}) and AB ($s = 8.6$~\AA{}) stackings.}
        \label{fig:e_int}
\end{figure*}

This section establishes a high-level \textit{ab initio} reference based on RPA for interlayer interactions in COF-1. Figure~\ref{fig:e_int}a shows the small bilayer model with a single hexagonal pore in the upper panel (top and side view). The large model with seven pores is shown below for  three characteristic stackings denoted as AA, AA$'$ and AB. The upper layer is drawn in red and the lower one in blue. AA denotes the eclipsed geometry, where the layers are on top of each other. For AA$'$, the upper layer is laterally shifted by 1.6~{\AA} along the zigzag vertices of the hexagonal pore, whereas AB corresponds to a shift of 8.6~\AA. 
 
Figures~\ref{fig:e_int}b and \ref{fig:e_int}c show the interaction energy $E_{\text{int}}$ (Eq.~\eqref{eq:eint}) as a function of the lateral shift $s$ over the range  0--10~\AA{} for the small and large systems, respectively. These curves represent a 1D rigid scan of the PES along the shift direction. The PES scans are reported for our low-scaling RPA and at the DFT-PBE level using different dispersion corrections, namely, the Tkatchenko-Scheffler\cite{Tkatchenko2009} (TS) and many-body dispersion (MBD) models\cite{MBD} and Grimme's D3 correction.\cite{Grimme2010} We also display the latter in combination with the Becke-Johnson (BJ) damping, which we denote as D3(BJ).\cite{Grimme2011} The RPA energies are CP-corrected because the BSSE is known to be large for methods that depend explicitly on virtual states\cite{Eshuis2012}, which we also observed in this work. 
The correction $\Delta E_{\text{CP}}$ depends on the basis set and reaches up to 82.1~meV/atom for the smaller basis sets, see Tables~S15--S19. The DFT-PBE interaction energies are not CP-corrected.
As shown in Figure~S9 (SI), the effect of the CP correction is less than 0.4 meV/atom for PBE+TS.

Before comparing the performance of different dispersion-corrected DFT models to RPA, we assess the basis set convergence of RPA for the small model in Figure~\ref{fig:e_int}b. We compare the cc-pVXZ basis family for $X=2\mathrm{-}4$  as well as NAO basis sets of \textit{tier}1 and \textit{tier}2 quality. Within each family, enlarging the basis set lowers the interaction energy at every shift, and the curves approach each other systematically.  Taking the largest basis set, cc-pVQZ, as the reference, the cc-pVDZ interaction energies are too high by 4.6 to 8.2 meV/atom, those obtained with cc-pVTZ by 0.8 to 2.4 meV/atom; in the NAO family, \textit{tier}1 deviates by 1.9 to 5.5 meV/atom from cc-pVQZ, while \textit{tier}2 reproduces the cc-pVQZ result almost exactly with errors of -0.2 to 0.9 meV/atom over the entire lateral shift range. The agreement between the largest GTO and NAO basis sets is valuable in practice because cc-pVQZ tends to become ill-conditioned, and increasingly so as the system grows. The compact \textit{tier}2 NAO basis set thus offers a numerically robust alternative of comparable accuracy for even larger systems.

Figure~\ref{fig:e_int}b clearly demonstrates that reaching basis set convergence in RPA is mandatory, not only for quantitative, but also for qualitative agreement: With cc-pVDZ, the interaction energy at the eclipsed AA stacking is positive (1.93 meV/atom), and it remains positive at $s = 0.4$~\AA, i.e., the bilayer would be predicted to be unbound in this configuration, in qualitative disagreement with the larger basis sets, which all give a bound AA stacking ($-3.51$, $-5.41$ and $-5.39$ meV/atom with cc-pVTZ, cc-pVQZ and \textit{tier}2 respectively). \textit{tier}1 performs only marginally better, giving an almost vanishing interaction energy at AA ($-0.17$ meV/atom). Moreover, both cc-pVDZ and \textit{tier}1 place the minimum of the curve at 4.0~\AA{}, rather than in the region around 1.6--2.4~\AA{} predicted by the larger basis sets. This discrepancy arises because their errors are largest at small shifts, where the overlap between the layers is greatest. Double-$\zeta$ basis sets or \textit{tier}1 NAOs are therefore not suitable for describing the stacking of COF-1 and basis sets of at least triple-$\zeta$ quality are required to obtain even a qualitatively correct energy profile.

For the large model (Figure~\ref{fig:e_int}c), we compute the RPA interaction energies at the cc-pVTZ level. Calculations with NAO \textit{tier}2 are possible for this system size but considerably more resource-intensive. cc-pVQZ is even more expensive than \textit{tier}2 NAOs and suffers from ill-conditioning at these system sizes. Using cc-pVTZ is nevertheless supported by the results for the small model, for which the cc-pVTZ and cc-pVQZ curves exhibit the same shape, with the cc-pVTZ interaction energies being weaker by only about 0.8 to 2.4 meV/atom. Transferring the basis set convergence result to the large model is further justified by the fact that the small model already reproduces large parts of the energy curve qualitatively. Comparing the PBE+TS results and the RPA (cc-pVTZ) results between Figures~\ref{fig:e_int}b and \ref{fig:e_int}c, we see that the curves are very similar between 0--6~{\AA}, whereas qualitative differences appear for both methods beyond that. 

In Figure~\ref{fig:e_int}c, in addition to RPA and PBE+TS, we report the results for PBE+MBD, PBE+D3 and PBE+D3(BJ). All methods predict approximately the AA$'$ stacking ($s=1.6$~{\AA}) as the minimum-energy configuration, in agreement with previous literature.\cite{Lukose2011,Zhang2022,Bas2024,Winkler2021,Steentjes2025} For all methods, the minimum is slightly shifted to $s=1.8\mathrm{-}2.0$~{\AA}, which we attribute to finite size errors, since the periodic models at the same level of theory place the minimum exactly at 1.6~{\AA}, see Figure~S8. Furthermore, all methods except PBE+TS predict the interaction energies to follow the order AA$'$<AB<AA, whereas PBE+TS yields equal interaction energies for AB and AA. The PBE+TS curve therefore differs in shape from the RPA curve, while the PBE+D3, PBE+D3(BJ) and PBE+MBD curves closely resemble it. Quantitatively, all DFT methods differ substantially in the depth of the interaction energy curves. The minimum interaction energies change from -19.87, -20.15, -22.92 to -30.73 meV/atom for PBE+D3,  PBE+D3(BJ), PBE+MBD, and PBE+TS, respectively, compared with -16.59 meV/atom for RPA. 
The substantially stronger binding obtained with TS may be related to its pairwise-additive treatment of dispersion, which does not explicitly account for collective many-body screening effects. Consistent with this interpretation, MBD treatment reduces the binding strength by approximately 8~meV per atom relative to TS.

Regarding the shape of the curve and the magnitude of the interaction energy, the D3-based corrections best reproduce the RPA result. A comparison at the DFT level between the large finite bilayer and the periodic layered bulk material (Figure~S8 in the SI) shows that the curves have essentially the same shape, with the periodic curve shifted to lower interaction energies. We therefore expect this conclusion to hold for extended COF-1 as well.

\section{Conclusions}\label{sec:conclusions}

We have presented a highly accurate low-scaling RPA implementation within an NAO framework based on the space-time method and the RI-RS approach, featuring extensive parallelization and GPU acceleration. As part of this development, we established an active-learning workflow based on Bayesian optimization to generate optimized RI-RS grids for GTO and NAO basis sets. The accuracy of the low-scaling implementation was assessed using the Thiel test set, for which we obtained excellent agreement with the canonical implementation, with MAEs below 0.025~meV/electron across all basis set types. The deviations are, almost without exception, within 0.05~meV/electron. In additional tests on large finite systems, the errors remained within the same bound, showing no dependence on system size and dimensionality. We found that, in combination with the minimax grids of the GreenX library\cite{Azizi2023}, the space-time formulation adds no error beyond that of the RI-RS approximation itself.\cite{Azizi2023}

We investigated the system-size scaling of our low-scaling implementation using 1D, 2D and 3D model systems. The calculations exhibit sub-cubic scaling for the 1D and 2D systems, while the scaling approaches cubic for 3D systems when using cc-pVTZ and \textit{tier}2 basis sets. Strong scaling tests demonstrate efficient parallelization up to 49,152 CPU cores. The GPU implementation was also demonstrated on systems containing up to 253 atoms, using 64 GH200 GPUs distributed across 16 nodes. Together, these developments enable RPA calculations on systems containing more than 1000 atoms, using triple-$\zeta$ quality basis sets, opening up new possibilities for applying RPA to large molecular systems of any dimensionality.

Finally, we applied the new implementation to finite size bilayer models of COF-1 to assess the performance of four different dispersion-corrected density functional approximations against RPA. We showed that RPA interaction energies depend strongly on the basis set and that at least triple-$\zeta$ quality is required for a reliable reference. Measured against this reference, all four dispersion corrections predict a similar preferred stacking, but their interlayer interaction energies differ substantially from each other. The two D3 variants, PBE+D3 and PBE+D3(BJ), come closest to RPA, followed by PBE+MBD, whereas PBE+TS strongly overbinds. Whether this ranking transfers to other layered frameworks remains to be seen. 

Future work includes porting the GPU implementation to HIP and adding dedicated GPU kernels for steps of the RI-RS and polarizability construction that cannot exploit GPU library support. We also plan to test an attenuated Coulomb metric for the RI-RS fitting, which would exploit sparsity in the three-center electron-repulsion integrals and speed up their construction, and to extend the method to periodic systems. Another goal is a low-scaling yet accurate RI-RS based formulation of the HF EXX. Furthermore, we will consider adding the renormalized single-excitation (rSE) correction~\cite{Ren2011,Ren2013} to the RPA and, in the long term, extending the framework to renormalized second-order perturbation theory~\cite{Paier2012,Ren2013} (rPT2), which adds both rSE and second-order screened exchange (SOSEX) to the RPA correlation energy.

\section*{Acknowledgments}


M.L. thanks Victor Yu for fruitful discussions about GPU acceleration.
This work has been supported by the European Union Horizon 2020 research and innovation program under the Grant Agreement No 951786 (NOMAD CoE).
The German Research Foundation supported P.R. through Germany’s Excellence Strategy – EXC 2089/2 – 390776260 and 
D.G. through the Emmy Noether Programme (project number 453275048).
Innovation Study Exa4GW has received funding through the Inno4scale project, which is funded by the European High-Performance Computing Joint Undertaking (JU) under Grant Agreement No 101118139. The JU receives support from the European Union's Horizon Europe Programme.
The authors acknowledge the computing time made available to them on the high-performance computer Noctua 2 at the NHR Center Paderborn Center for Parallel Computing (PC2). This center is jointly supported by the Federal Ministry of Research, Technology and Space and the state governments participating in the National High-Performance Computing (NHR) joint funding program (www.nhr-verein.de/en/our-partners).
The authors thank the Gauss Centre for Supercomputing e.V. (GCS) for providing computing time on the supercomputers JUWELS and JUPITER at the Jülich Supercomputing Centre via the John von Neumann Institute for Computing. JUWELS and JUPITER are supported by the EuroHPC JU and GCS through funding by the European Commission, the German Federal Ministry of Research, Technology and Space, and the Ministry of Culture and Science of the State of North Rhine-Westphalia.
We acknowledge the EuroHPC JU for awarding this project access to the EuroHPC supercomputer LUMI, hosted by CSC (Finland) and the LUMI consortium through a EuroHPC Regular Access call.

\section*{Supporting Information}


The following files are available free of charge.
\begin{itemize}
    \item Supporting\_Information.pdf: Contains the raw data for the accuracy and performance benchmarks of the low-scaling RPA implementation, as well as the interaction energies obtained from the RPA and PBE-based dispersion-corrected calculations for COF-1.  
\end{itemize}

\mciteErrorOnUnknownfalse
\bibliography{references.bib}

\providecommand{\latin}[1]{#1}
\makeatletter
\providecommand{\doi}
  {\begingroup\let\do\@makeother\dospecials
  \catcode`\{=1 \catcode`\}=2 \doi@aux}
\providecommand{\doi@aux}[1]{\endgroup\texttt{#1}}
\makeatother
\providecommand*\mcitethebibliography{\thebibliography}
\csname @ifundefined\endcsname{endmcitethebibliography}  {\let\endmcitethebibliography\endthebibliography}{}
\begin{mcitethebibliography}{96}
\providecommand*\natexlab[1]{#1}
\providecommand*\mciteSetBstSublistMode[1]{}
\providecommand*\mciteSetBstMaxWidthForm[2]{}
\providecommand*\mciteBstWouldAddEndPuncttrue
  {\def\EndOfBibitem{\unskip.}}
\providecommand*\mciteBstWouldAddEndPunctfalse
  {\let\EndOfBibitem\relax}
\providecommand*\mciteSetBstMidEndSepPunct[3]{}
\providecommand*\mciteSetBstSublistLabelBeginEnd[3]{}
\providecommand*\EndOfBibitem{}
\mciteSetBstSublistMode{f}
\mciteSetBstMaxWidthForm{subitem}{(\alph{mcitesubitemcount})}
\mciteSetBstSublistLabelBeginEnd
  {\mcitemaxwidthsubitemform\space}
  {\relax}
  {\relax}

\bibitem[Hohenberg and Kohn(1964)Hohenberg, and Kohn]{Hohenberg1964}
Hohenberg,~P.; Kohn,~W. {Inhomogeneous Electron Gas}. \emph{Phys. Rev.} \textbf{1964}, \emph{136}, B864--B871\relax
\mciteBstWouldAddEndPuncttrue
\mciteSetBstMidEndSepPunct{\mcitedefaultmidpunct}
{\mcitedefaultendpunct}{\mcitedefaultseppunct}\relax
\EndOfBibitem
\bibitem[Kohn and Sham(1965)Kohn, and Sham]{Kohn1965}
Kohn,~W.; Sham,~L.~J. {Self-Consistent Equations Including Exchange and Correlation Effects}. \emph{Phys. Rev.} \textbf{1965}, \emph{140}, A1133--A1138\relax
\mciteBstWouldAddEndPuncttrue
\mciteSetBstMidEndSepPunct{\mcitedefaultmidpunct}
{\mcitedefaultendpunct}{\mcitedefaultseppunct}\relax
\EndOfBibitem
\bibitem[Cohen \latin{et~al.}(2012)Cohen, Mori-S{\'a}nchez, and Yang]{Cohen2012}
Cohen,~A.~J.; Mori-S{\'a}nchez,~P.; Yang,~W. {Challenges for Density Functional Theory}. \emph{Chem. Rev.} \textbf{2012}, \emph{112}, 289--320\relax
\mciteBstWouldAddEndPuncttrue
\mciteSetBstMidEndSepPunct{\mcitedefaultmidpunct}
{\mcitedefaultendpunct}{\mcitedefaultseppunct}\relax
\EndOfBibitem
\bibitem[Klime{\v{s}} and Michaelides(2012)Klime{\v{s}}, and Michaelides]{Klimes2012}
Klime{\v{s}},~J.; Michaelides,~A. {Perspective: Advances and challenges in treating van der Waals dispersion forces in density functional theory}. \emph{J. Chem. Phys.} \textbf{2012}, \emph{137}, 120901\relax
\mciteBstWouldAddEndPuncttrue
\mciteSetBstMidEndSepPunct{\mcitedefaultmidpunct}
{\mcitedefaultendpunct}{\mcitedefaultseppunct}\relax
\EndOfBibitem
\bibitem[Grimme \latin{et~al.}(2016)Grimme, Hansen, Brandenburg, and Bannwarth]{Grimme2016}
Grimme,~S.; Hansen,~A.; Brandenburg,~J.~G.; Bannwarth,~C. {Dispersion-Corrected Mean-Field Electronic Structure Methods}. \emph{Chem. Rev.} \textbf{2016}, \emph{116}, 5105--5154\relax
\mciteBstWouldAddEndPuncttrue
\mciteSetBstMidEndSepPunct{\mcitedefaultmidpunct}
{\mcitedefaultendpunct}{\mcitedefaultseppunct}\relax
\EndOfBibitem
\bibitem[Tkatchenko and Scheffler(2009)Tkatchenko, and Scheffler]{Tkatchenko2009}
Tkatchenko,~A.; Scheffler,~M. {Accurate Molecular van der Waals Interactions from Ground-State Electron Density and Free-Atom Reference Data}. \emph{Phys. Rev. Lett.} \textbf{2009}, \emph{102}, 073005\relax
\mciteBstWouldAddEndPuncttrue
\mciteSetBstMidEndSepPunct{\mcitedefaultmidpunct}
{\mcitedefaultendpunct}{\mcitedefaultseppunct}\relax
\EndOfBibitem
\bibitem[Tkatchenko \latin{et~al.}(2012)Tkatchenko, DiStasio, Car, and Scheffler]{MBD}
Tkatchenko,~A.; DiStasio,~R.~A.; Car,~R.; Scheffler,~M. {Accurate and Efficient Method for Many-Body van der Waals Interactions}. \emph{Phys. Rev. Lett.} \textbf{2012}, \emph{108}, 236402\relax
\mciteBstWouldAddEndPuncttrue
\mciteSetBstMidEndSepPunct{\mcitedefaultmidpunct}
{\mcitedefaultendpunct}{\mcitedefaultseppunct}\relax
\EndOfBibitem
\bibitem[Emrem \latin{et~al.}(2022)Emrem, Kempt, Finzel, and Heine]{Emrem2022}
Emrem,~B.; Kempt,~R.; Finzel,~K.; Heine,~T. {London Dispersion-Corrected Density Functionals Applied to van der Waals Stacked Layered Materials: Validation of Structure, Energy, and Electronic Properties}. \emph{Adv. Theory Simul.} \textbf{2022}, \emph{5}, 2200055\relax
\mciteBstWouldAddEndPuncttrue
\mciteSetBstMidEndSepPunct{\mcitedefaultmidpunct}
{\mcitedefaultendpunct}{\mcitedefaultseppunct}\relax
\EndOfBibitem
\bibitem[Bohm and Pines(1953)Bohm, and Pines]{rpa_bohm1953}
Bohm,~D.; Pines,~D. {A Collective Description of Electron Interactions: III. Coulomb Interactions in a Degenerate Electron Gas}. \emph{Phys. Rev.} \textbf{1953}, \emph{92}, 609--625\relax
\mciteBstWouldAddEndPuncttrue
\mciteSetBstMidEndSepPunct{\mcitedefaultmidpunct}
{\mcitedefaultendpunct}{\mcitedefaultseppunct}\relax
\EndOfBibitem
\bibitem[Gell-Mann and Brueckner(1957)Gell-Mann, and Brueckner]{rpa_gellmann1957}
Gell-Mann,~M.; Brueckner,~K.~A. {Correlation Energy of an Electron Gas at High Density}. \emph{Phys. Rev.} \textbf{1957}, \emph{106}, 364--368\relax
\mciteBstWouldAddEndPuncttrue
\mciteSetBstMidEndSepPunct{\mcitedefaultmidpunct}
{\mcitedefaultendpunct}{\mcitedefaultseppunct}\relax
\EndOfBibitem
\bibitem[Furche(2001)]{Furche2001}
Furche,~F. {Molecular tests of the random phase approximation to the exchange-correlation energy functional}. \emph{Phys. Rev. B} \textbf{2001}, \emph{64}, 195120\relax
\mciteBstWouldAddEndPuncttrue
\mciteSetBstMidEndSepPunct{\mcitedefaultmidpunct}
{\mcitedefaultendpunct}{\mcitedefaultseppunct}\relax
\EndOfBibitem
\bibitem[Eshuis \latin{et~al.}(2012)Eshuis, Bates, and Furche]{Eshuis2012}
Eshuis,~H.; Bates,~J.~E.; Furche,~F. {Electron correlation methods based on the random phase approximation}. \emph{Theor. Chem. Acc.} \textbf{2012}, \emph{131}, 1084\relax
\mciteBstWouldAddEndPuncttrue
\mciteSetBstMidEndSepPunct{\mcitedefaultmidpunct}
{\mcitedefaultendpunct}{\mcitedefaultseppunct}\relax
\EndOfBibitem
\bibitem[Ren \latin{et~al.}(2012)Ren, Rinke, Joas, and Scheffler]{RPARen2012}
Ren,~X.; Rinke,~P.; Joas,~C.; Scheffler,~M. {Random-phase approximation and its applications in computational chemistry and materials science}. \emph{J. Mater. Sci.} \textbf{2012}, \emph{47}, 7447--7471\relax
\mciteBstWouldAddEndPuncttrue
\mciteSetBstMidEndSepPunct{\mcitedefaultmidpunct}
{\mcitedefaultendpunct}{\mcitedefaultseppunct}\relax
\EndOfBibitem
\bibitem[Ren \latin{et~al.}(2011)Ren, Tkatchenko, Rinke, and Scheffler]{Ren2011}
Ren,~X.; Tkatchenko,~A.; Rinke,~P.; Scheffler,~M. {Beyond the Random-Phase Approximation for the Electron Correlation Energy: The Importance of Single Excitations}. \emph{Phys. Rev. Lett.} \textbf{2011}, \emph{106}, 153003\relax
\mciteBstWouldAddEndPuncttrue
\mciteSetBstMidEndSepPunct{\mcitedefaultmidpunct}
{\mcitedefaultendpunct}{\mcitedefaultseppunct}\relax
\EndOfBibitem
\bibitem[Paier \latin{et~al.}(2012)Paier, Ren, Rinke, Scuseria, Gr{\"u}neis, Kresse, and Scheffler]{Paier2012}
Paier,~J.; Ren,~X.; Rinke,~P.; Scuseria,~G.~E.; Gr{\"u}neis,~A.; Kresse,~G.; Scheffler,~M. {Assessment of correlation energies based on the random-phase approximation}. \emph{New J. Phys.} \textbf{2012}, \emph{14}, 043002\relax
\mciteBstWouldAddEndPuncttrue
\mciteSetBstMidEndSepPunct{\mcitedefaultmidpunct}
{\mcitedefaultendpunct}{\mcitedefaultseppunct}\relax
\EndOfBibitem
\bibitem[Ren \latin{et~al.}(2009)Ren, Rinke, and Scheffler]{Ren2009}
Ren,~X.; Rinke,~P.; Scheffler,~M. {Exploring the random phase approximation: Application to CO adsorbed on Cu(111)}. \emph{Phys. Rev. B} \textbf{2009}, \emph{80}, 045402\relax
\mciteBstWouldAddEndPuncttrue
\mciteSetBstMidEndSepPunct{\mcitedefaultmidpunct}
{\mcitedefaultendpunct}{\mcitedefaultseppunct}\relax
\EndOfBibitem
\bibitem[Schimka \latin{et~al.}(2010)Schimka, Harl, Stroppa, Gr{\"u}neis, Marsman, Mittendorfer, and Kresse]{Schimka2010}
Schimka,~L.; Harl,~J.; Stroppa,~A.; Gr{\"u}neis,~A.; Marsman,~M.; Mittendorfer,~F.; Kresse,~G. {Accurate surface and adsorption energies from many-body perturbation theory}. \emph{Nat. Mater.} \textbf{2010}, \emph{9}, 741--744\relax
\mciteBstWouldAddEndPuncttrue
\mciteSetBstMidEndSepPunct{\mcitedefaultmidpunct}
{\mcitedefaultendpunct}{\mcitedefaultseppunct}\relax
\EndOfBibitem
\bibitem[Harl and Kresse(2009)Harl, and Kresse]{Harl2009}
Harl,~J.; Kresse,~G. {Accurate Bulk Properties from Approximate Many-Body Techniques}. \emph{Phys. Rev. Lett.} \textbf{2009}, \emph{103}, 056401\relax
\mciteBstWouldAddEndPuncttrue
\mciteSetBstMidEndSepPunct{\mcitedefaultmidpunct}
{\mcitedefaultendpunct}{\mcitedefaultseppunct}\relax
\EndOfBibitem
\bibitem[Harl \latin{et~al.}(2010)Harl, Schimka, and Kresse]{Harl2010}
Harl,~J.; Schimka,~L.; Kresse,~G. {Assessing the quality of the random phase approximation for lattice constants and atomization energies of solids}. \emph{Phys. Rev. B} \textbf{2010}, \emph{81}, 115126\relax
\mciteBstWouldAddEndPuncttrue
\mciteSetBstMidEndSepPunct{\mcitedefaultmidpunct}
{\mcitedefaultendpunct}{\mcitedefaultseppunct}\relax
\EndOfBibitem
\bibitem[Eshuis and Furche(2011)Eshuis, and Furche]{Eshuis2011}
Eshuis,~H.; Furche,~F. {A Parameter-Free Density Functional That Works for Noncovalent Interactions}. \emph{J. Phys. Chem. Lett.} \textbf{2011}, \emph{2}, 983--989\relax
\mciteBstWouldAddEndPuncttrue
\mciteSetBstMidEndSepPunct{\mcitedefaultmidpunct}
{\mcitedefaultendpunct}{\mcitedefaultseppunct}\relax
\EndOfBibitem
\bibitem[Nguyen \latin{et~al.}(2020)Nguyen, Chen, Agee, Burow, Tang, and Furche]{Nguyen2020}
Nguyen,~B.~D.; Chen,~G.~P.; Agee,~M.~M.; Burow,~A.~M.; Tang,~M.~P.; Furche,~F. {Divergence of Many-Body Perturbation Theory for Noncovalent Interactions of Large Molecules}. \emph{J. Chem. Theory Comput.} \textbf{2020}, \emph{16}, 2258--2273\relax
\mciteBstWouldAddEndPuncttrue
\mciteSetBstMidEndSepPunct{\mcitedefaultmidpunct}
{\mcitedefaultendpunct}{\mcitedefaultseppunct}\relax
\EndOfBibitem
\bibitem[Bj{\"o}rkman \latin{et~al.}(2012)Bj{\"o}rkman, Gulans, Krasheninnikov, and Nieminen]{Bjorkman2012}
Bj{\"o}rkman,~T.; Gulans,~A.; Krasheninnikov,~A.~V.; Nieminen,~R.~M. {van der Waals Bonding in Layered Compounds from Advanced Density-Functional First-Principles Calculations}. \emph{Phys. Rev. Lett.} \textbf{2012}, \emph{108}, 235502\relax
\mciteBstWouldAddEndPuncttrue
\mciteSetBstMidEndSepPunct{\mcitedefaultmidpunct}
{\mcitedefaultendpunct}{\mcitedefaultseppunct}\relax
\EndOfBibitem
\bibitem[Emrem \latin{et~al.}(2024)Emrem, Joswig, and Heine]{Emrem2024}
Emrem,~B.; Joswig,~J.-O.; Heine,~T. {Precise structure and energy of group 6 transition metal dichalcogenide homo- and heterobilayers in high-symmetry configurations}. \emph{2D Mater.} \textbf{2024}, \emph{11}, 035011\relax
\mciteBstWouldAddEndPuncttrue
\mciteSetBstMidEndSepPunct{\mcitedefaultmidpunct}
{\mcitedefaultendpunct}{\mcitedefaultseppunct}\relax
\EndOfBibitem
\bibitem[Diercks and Yaghi(2017)Diercks, and Yaghi]{Diercks2017}
Diercks,~C.~S.; Yaghi,~O.~M. {The atom, the molecule, and the covalent organic framework}. \emph{Science} \textbf{2017}, \emph{355}, eaal1585\relax
\mciteBstWouldAddEndPuncttrue
\mciteSetBstMidEndSepPunct{\mcitedefaultmidpunct}
{\mcitedefaultendpunct}{\mcitedefaultseppunct}\relax
\EndOfBibitem
\bibitem[Geng \latin{et~al.}(2020)Geng, He, Liu, Dalapati, Tan, Li, Tao, Gong, Jiang, and Jiang]{Geng2020}
Geng,~K.; He,~T.; Liu,~R.; Dalapati,~S.; Tan,~K.~T.; Li,~Z.; Tao,~S.; Gong,~Y.; Jiang,~Q.; Jiang,~D. {Covalent Organic Frameworks: Design, Synthesis, and Functions}. \emph{Chem. Rev.} \textbf{2020}, \emph{120}, 8814--8933\relax
\mciteBstWouldAddEndPuncttrue
\mciteSetBstMidEndSepPunct{\mcitedefaultmidpunct}
{\mcitedefaultendpunct}{\mcitedefaultseppunct}\relax
\EndOfBibitem
\bibitem[C{\^o}t{\'e} \latin{et~al.}(2005)C{\^o}t{\'e}, Benin, Ockwig, O'Keeffe, Matzger, and Yaghi]{Cote2005}
C{\^o}t{\'e},~A.~P.; Benin,~A.~I.; Ockwig,~N.~W.; O'Keeffe,~M.; Matzger,~A.~J.; Yaghi,~O.~M. {Porous, Crystalline, Covalent Organic Frameworks}. \emph{Science} \textbf{2005}, \emph{310}, 1166--1170\relax
\mciteBstWouldAddEndPuncttrue
\mciteSetBstMidEndSepPunct{\mcitedefaultmidpunct}
{\mcitedefaultendpunct}{\mcitedefaultseppunct}\relax
\EndOfBibitem
\bibitem[Bas \latin{et~al.}(2024)Bas, Garcia~Alvarez, Schneemann, Heine, and Golze]{Bas2024}
Bas,~E.~E.; Garcia~Alvarez,~K.~M.; Schneemann,~A.; Heine,~T.; Golze,~D. {Robust Computation and Analysis of Vibrational Spectra of Layered Framework Materials Including Host--Guest Interactions}. \emph{J. Chem. Theory Comput.} \textbf{2024}, \emph{20}, 9547--9561\relax
\mciteBstWouldAddEndPuncttrue
\mciteSetBstMidEndSepPunct{\mcitedefaultmidpunct}
{\mcitedefaultendpunct}{\mcitedefaultseppunct}\relax
\EndOfBibitem
\bibitem[Chen \latin{et~al.}(2017)Chen, Voora, Agee, Balasubramani, and Furche]{Chen2017}
Chen,~G.~P.; Voora,~V.~K.; Agee,~M.~M.; Balasubramani,~S.~G.; Furche,~F. {Random-Phase Approximation Methods}. \emph{Annu. Rev. Phys. Chem.} \textbf{2017}, \emph{68}, 421--445\relax
\mciteBstWouldAddEndPuncttrue
\mciteSetBstMidEndSepPunct{\mcitedefaultmidpunct}
{\mcitedefaultendpunct}{\mcitedefaultseppunct}\relax
\EndOfBibitem
\bibitem[K{\'a}llay(2015)]{Kallay2015}
K{\'a}llay,~M. {Linear-scaling implementation of the direct random-phase approximation}. \emph{J. Chem. Phys.} \textbf{2015}, \emph{142}, 204105\relax
\mciteBstWouldAddEndPuncttrue
\mciteSetBstMidEndSepPunct{\mcitedefaultmidpunct}
{\mcitedefaultendpunct}{\mcitedefaultseppunct}\relax
\EndOfBibitem
\bibitem[Schurkus and Ochsenfeld(2016)Schurkus, and Ochsenfeld]{Schurkus2016}
Schurkus,~H.~F.; Ochsenfeld,~C. {Communication: An effective linear-scaling atomic-orbital reformulation of the random-phase approximation using a contracted double-Laplace transformation}. \emph{J. Chem. Phys.} \textbf{2016}, \emph{144}, 031101\relax
\mciteBstWouldAddEndPuncttrue
\mciteSetBstMidEndSepPunct{\mcitedefaultmidpunct}
{\mcitedefaultendpunct}{\mcitedefaultseppunct}\relax
\EndOfBibitem
\bibitem[Luenser \latin{et~al.}(2017)Luenser, Schurkus, and Ochsenfeld]{Luenser2017}
Luenser,~A.; Schurkus,~H.~F.; Ochsenfeld,~C. Vanishing-Overhead Linear-Scaling Random Phase Approximation by Cholesky Decomposition and an Attenuated Coulomb-Metric. \emph{J. Chem. Theory Comput.} \textbf{2017}, \emph{13}, 1647--1655\relax
\mciteBstWouldAddEndPuncttrue
\mciteSetBstMidEndSepPunct{\mcitedefaultmidpunct}
{\mcitedefaultendpunct}{\mcitedefaultseppunct}\relax
\EndOfBibitem
\bibitem[Graf \latin{et~al.}(2018)Graf, Beuerle, Schurkus, Luenser, Savasci, and Ochsenfeld]{Graf2018}
Graf,~D.; Beuerle,~M.; Schurkus,~H.~F.; Luenser,~A.; Savasci,~G.; Ochsenfeld,~C. Accurate and Efficient Parallel Implementation of an Effective Linear-Scaling Direct Random Phase Approximation Method. \emph{J. Chem. Theory Comput.} \textbf{2018}, \emph{14}, 2505--2515\relax
\mciteBstWouldAddEndPuncttrue
\mciteSetBstMidEndSepPunct{\mcitedefaultmidpunct}
{\mcitedefaultendpunct}{\mcitedefaultseppunct}\relax
\EndOfBibitem
\bibitem[Drontschenko \latin{et~al.}(2021)Drontschenko, Graf, Laqua, and Ochsenfeld]{Drontschenko2021}
Drontschenko,~V.; Graf,~D.; Laqua,~H.; Ochsenfeld,~C. Lagrangian-Based Minimal-Overhead Batching Scheme for the Efficient Integral-Direct Evaluation of the {RPA} Correlation Energy. \emph{J. Chem. Theory Comput.} \textbf{2021}, \emph{17}, 5623--5634\relax
\mciteBstWouldAddEndPuncttrue
\mciteSetBstMidEndSepPunct{\mcitedefaultmidpunct}
{\mcitedefaultendpunct}{\mcitedefaultseppunct}\relax
\EndOfBibitem
\bibitem[Rojas \latin{et~al.}(1995)Rojas, Godby, and Needs]{Rojas1995}
Rojas,~H.~N.; Godby,~R.~W.; Needs,~R.~J. {Space-Time Method for \textit{Ab Initio} Calculations of Self-Energies and Dielectric Response Functions of Solids}. \emph{Phys. Rev. Lett.} \textbf{1995}, \emph{74}, 1827--1830\relax
\mciteBstWouldAddEndPuncttrue
\mciteSetBstMidEndSepPunct{\mcitedefaultmidpunct}
{\mcitedefaultendpunct}{\mcitedefaultseppunct}\relax
\EndOfBibitem
\bibitem[Rieger \latin{et~al.}(1999)Rieger, Steinbeck, White, Rojas, and Godby]{Rieger1999}
Rieger,~M.~M.; Steinbeck,~L.; White,~I.~D.; Rojas,~H.~N.; Godby,~R.~W. {The $GW$ space-time method for the self-energy of large systems}. \emph{Comput. Phys. Commun.} \textbf{1999}, \emph{117}, 211--228\relax
\mciteBstWouldAddEndPuncttrue
\mciteSetBstMidEndSepPunct{\mcitedefaultmidpunct}
{\mcitedefaultendpunct}{\mcitedefaultseppunct}\relax
\EndOfBibitem
\bibitem[Kaltak \latin{et~al.}(2014)Kaltak, Klime{\v{s}}, and Kresse]{Kaltak2014_JCTC}
Kaltak,~M.; Klime{\v{s}},~J.; Kresse,~G. {Low Scaling Algorithms for the Random Phase Approximation: Imaginary Time and Laplace Transformations}. \emph{J. Chem. Theory Comput.} \textbf{2014}, \emph{10}, 2498--2507\relax
\mciteBstWouldAddEndPuncttrue
\mciteSetBstMidEndSepPunct{\mcitedefaultmidpunct}
{\mcitedefaultendpunct}{\mcitedefaultseppunct}\relax
\EndOfBibitem
\bibitem[Kaltak \latin{et~al.}(2014)Kaltak, Klime{\v{s}}, and Kresse]{Kaltak2014_PRB}
Kaltak,~M.; Klime{\v{s}},~J.; Kresse,~G. {Cubic scaling algorithm for the random phase approximation: Self-interstitials and vacancies in Si}. \emph{Phys. Rev. B} \textbf{2014}, \emph{90}, 054115\relax
\mciteBstWouldAddEndPuncttrue
\mciteSetBstMidEndSepPunct{\mcitedefaultmidpunct}
{\mcitedefaultendpunct}{\mcitedefaultseppunct}\relax
\EndOfBibitem
\bibitem[Wilhelm \latin{et~al.}(2016)Wilhelm, Seewald, Del~Ben, and Hutter]{Wilhelm2016}
Wilhelm,~J.; Seewald,~P.; Del~Ben,~M.; Hutter,~J. {Large-Scale Cubic-Scaling Random Phase Approximation Correlation Energy Calculations Using a Gaussian Basis}. \emph{J. Chem. Theory Comput.} \textbf{2016}, \emph{12}, 5851--5859\relax
\mciteBstWouldAddEndPuncttrue
\mciteSetBstMidEndSepPunct{\mcitedefaultmidpunct}
{\mcitedefaultendpunct}{\mcitedefaultseppunct}\relax
\EndOfBibitem
\bibitem[F{\"o}rster and Visscher(2020)F{\"o}rster, and Visscher]{Forster2020}
F{\"o}rster,~A.; Visscher,~L. {Low-Order Scaling $G_0W_0$ by Pair Atomic Density Fitting}. \emph{J. Chem. Theory Comput.} \textbf{2020}, \emph{16}, 7381--7399\relax
\mciteBstWouldAddEndPuncttrue
\mciteSetBstMidEndSepPunct{\mcitedefaultmidpunct}
{\mcitedefaultendpunct}{\mcitedefaultseppunct}\relax
\EndOfBibitem
\bibitem[Spadetto \latin{et~al.}(2023)Spadetto, Philipsen, F{\"o}rster, and Visscher]{Spadetto2023}
Spadetto,~E.; Philipsen,~P. H.~T.; F{\"o}rster,~A.; Visscher,~L. {Toward Pair Atomic Density Fitting for Correlation Energies with Benchmark Accuracy}. \emph{J. Chem. Theory Comput.} \textbf{2023}, \emph{19}, 1499--1516\relax
\mciteBstWouldAddEndPuncttrue
\mciteSetBstMidEndSepPunct{\mcitedefaultmidpunct}
{\mcitedefaultendpunct}{\mcitedefaultseppunct}\relax
\EndOfBibitem
\bibitem[Shi \latin{et~al.}(2024)Shi, Lin, Zhang, He, and Ren]{Shi2024}
Shi,~R.; Lin,~P.; Zhang,~M.-Y.; He,~L.; Ren,~X. {Subquadratic-scaling real-space random phase approximation correlation energy calculations for periodic systems with numerical atomic orbitals}. \emph{Phys. Rev. B} \textbf{2024}, \emph{109}, 035103\relax
\mciteBstWouldAddEndPuncttrue
\mciteSetBstMidEndSepPunct{\mcitedefaultmidpunct}
{\mcitedefaultendpunct}{\mcitedefaultseppunct}\relax
\EndOfBibitem
\bibitem[Duchemin and Blase(2019)Duchemin, and Blase]{BlaseRPA}
Duchemin,~I.; Blase,~X. {Separable resolution-of-the-identity with all-electron Gaussian bases: Application to cubic-scaling RPA}. \emph{J. Chem. Phys.} \textbf{2019}, \emph{150}, 174120\relax
\mciteBstWouldAddEndPuncttrue
\mciteSetBstMidEndSepPunct{\mcitedefaultmidpunct}
{\mcitedefaultendpunct}{\mcitedefaultseppunct}\relax
\EndOfBibitem
\bibitem[Duchemin and Blase(2021)Duchemin, and Blase]{BlaseGW}
Duchemin,~I.; Blase,~X. {Cubic-Scaling All-Electron $GW$ Calculations with a Separable Density-Fitting Space-Time Approach}. \emph{J. Chem. Theory Comput.} \textbf{2021}, \emph{17}, 2383--2393\relax
\mciteBstWouldAddEndPuncttrue
\mciteSetBstMidEndSepPunct{\mcitedefaultmidpunct}
{\mcitedefaultendpunct}{\mcitedefaultseppunct}\relax
\EndOfBibitem
\bibitem[Delesma \latin{et~al.}(2024)Delesma, Leucke, Golze, and Rinke]{Delesma2024}
Delesma,~F.~A.; Leucke,~M.; Golze,~D.; Rinke,~P. {Benchmarking the accuracy of the separable resolution of the identity approach for correlated methods in the numeric atom-centered orbitals framework}. \emph{J. Chem. Phys.} \textbf{2024}, \emph{160}, 024118\relax
\mciteBstWouldAddEndPuncttrue
\mciteSetBstMidEndSepPunct{\mcitedefaultmidpunct}
{\mcitedefaultendpunct}{\mcitedefaultseppunct}\relax
\EndOfBibitem
\bibitem[Tyagi \latin{et~al.}(2026)Tyagi, Graml, and Wilhelm]{Tyagi2026}
Tyagi,~R.; Graml,~M.; Wilhelm,~J. {Low-Scaling $G_0W_0$ with Real-Space Resolution of the Identity for Thousands of Atoms}. arXiv:2612.18643 [physics.chem-ph], 2026\relax
\mciteBstWouldAddEndPuncttrue
\mciteSetBstMidEndSepPunct{\mcitedefaultmidpunct}
{\mcitedefaultendpunct}{\mcitedefaultseppunct}\relax
\EndOfBibitem
\bibitem[Graml \latin{et~al.}(2026)Graml, Tyagi, Pasquier, Marek, and Wilhelm]{Graml2026}
Graml,~M.; Tyagi,~R.; Pasquier,~R.; Marek,~{\v{S}}.; Wilhelm,~J. {Optical absorption spectra from the $GW$-Bethe-Salpeter framework for thousands of atoms}. arXiv:2610.11767 [physics.chem-ph], 2026\relax
\mciteBstWouldAddEndPuncttrue
\mciteSetBstMidEndSepPunct{\mcitedefaultmidpunct}
{\mcitedefaultendpunct}{\mcitedefaultseppunct}\relax
\EndOfBibitem
\bibitem[Lu and Ying(2015)Lu, and Ying]{LuYing2015}
Lu,~J.; Ying,~L. {Compression of the electron repulsion integral tensor in tensor hypercontraction format with cubic scaling cost}. \emph{J. Comput. Phys.} \textbf{2015}, \emph{302}, 329--335\relax
\mciteBstWouldAddEndPuncttrue
\mciteSetBstMidEndSepPunct{\mcitedefaultmidpunct}
{\mcitedefaultendpunct}{\mcitedefaultseppunct}\relax
\EndOfBibitem
\bibitem[Lu and Thicke(2017)Lu, and Thicke]{LuThicke2017}
Lu,~J.; Thicke,~K. {Cubic scaling algorithms for RPA correlation using interpolative separable density fitting}. \emph{J. Comput. Phys.} \textbf{2017}, \emph{351}, 187--202\relax
\mciteBstWouldAddEndPuncttrue
\mciteSetBstMidEndSepPunct{\mcitedefaultmidpunct}
{\mcitedefaultendpunct}{\mcitedefaultseppunct}\relax
\EndOfBibitem
\bibitem[Hu \latin{et~al.}(2017)Hu, Lin, and Yang]{Hu2017}
Hu,~W.; Lin,~L.; Yang,~C. {Interpolative Separable Density Fitting Decomposition for Accelerating Hybrid Density Functional Calculations with Applications to Defects in Silicon}. \emph{J. Chem. Theory Comput.} \textbf{2017}, \emph{13}, 5420--5431\relax
\mciteBstWouldAddEndPuncttrue
\mciteSetBstMidEndSepPunct{\mcitedefaultmidpunct}
{\mcitedefaultendpunct}{\mcitedefaultseppunct}\relax
\EndOfBibitem
\bibitem[Schreiber \latin{et~al.}(2008)Schreiber, Silva-Junior, Sauer, and Thiel]{thielset}
Schreiber,~M.; Silva-Junior,~M.~R.; Sauer,~S. P.~A.; Thiel,~W. {Benchmarks for electronically excited states: CASPT2, CC2, CCSD, and CC3}. \emph{J. Chem. Phys.} \textbf{2008}, \emph{128}, 134110\relax
\mciteBstWouldAddEndPuncttrue
\mciteSetBstMidEndSepPunct{\mcitedefaultmidpunct}
{\mcitedefaultendpunct}{\mcitedefaultseppunct}\relax
\EndOfBibitem
\bibitem[Whitten(1973)]{Whitten73}
Whitten,~J.~L. {Coulombic potential energy integrals and approximations}. \emph{J. Chem. Phys.} \textbf{1973}, \emph{58}, 4496--4501\relax
\mciteBstWouldAddEndPuncttrue
\mciteSetBstMidEndSepPunct{\mcitedefaultmidpunct}
{\mcitedefaultendpunct}{\mcitedefaultseppunct}\relax
\EndOfBibitem
\bibitem[Dunlap \latin{et~al.}(1979)Dunlap, Connolly, and Sabin]{Dunlap79}
Dunlap,~B.~I.; Connolly,~J. W.~D.; Sabin,~J.~R. {On some approximations in applications of X$\alpha$ theory}. \emph{J. Chem. Phys.} \textbf{1979}, \emph{71}, 3396--3402\relax
\mciteBstWouldAddEndPuncttrue
\mciteSetBstMidEndSepPunct{\mcitedefaultmidpunct}
{\mcitedefaultendpunct}{\mcitedefaultseppunct}\relax
\EndOfBibitem
\bibitem[Vahtras \latin{et~al.}(1993)Vahtras, Alml{\"o}f, and Feyereisen]{Vahtras93}
Vahtras,~O.; Alml{\"o}f,~J.; Feyereisen,~M.~W. {Integral approximations for LCAO-SCF calculations}. \emph{Chem. Phys. Lett.} \textbf{1993}, \emph{213}, 514--518\relax
\mciteBstWouldAddEndPuncttrue
\mciteSetBstMidEndSepPunct{\mcitedefaultmidpunct}
{\mcitedefaultendpunct}{\mcitedefaultseppunct}\relax
\EndOfBibitem
\bibitem[Feyereisen \latin{et~al.}(1993)Feyereisen, Fitzgerald, and Komornicki]{Feyereisen93}
Feyereisen,~M.; Fitzgerald,~G.; Komornicki,~A. {Use of approximate integrals in ab initio theory. An application in MP2 energy calculations}. \emph{Chem. Phys. Lett.} \textbf{1993}, \emph{208}, 359--363\relax
\mciteBstWouldAddEndPuncttrue
\mciteSetBstMidEndSepPunct{\mcitedefaultmidpunct}
{\mcitedefaultendpunct}{\mcitedefaultseppunct}\relax
\EndOfBibitem
\bibitem[Weigend(2002)]{Weigend02}
Weigend,~F. {A fully direct RI-HF algorithm: Implementation, optimised auxiliary basis sets, demonstration of accuracy and efficiency}. \emph{Phys. Chem. Chem. Phys.} \textbf{2002}, \emph{4}, 4285--4291\relax
\mciteBstWouldAddEndPuncttrue
\mciteSetBstMidEndSepPunct{\mcitedefaultmidpunct}
{\mcitedefaultendpunct}{\mcitedefaultseppunct}\relax
\EndOfBibitem
\bibitem[Todorovi{\'c} \latin{et~al.}(2019)Todorovi{\'c}, Gutmann, Corander, and Rinke]{boss}
Todorovi{\'c},~M.; Gutmann,~M.~U.; Corander,~J.; Rinke,~P. {Bayesian inference of atomistic structure in functional materials}. \emph{npj Comput. Mater.} \textbf{2019}, \emph{5}, 35\relax
\mciteBstWouldAddEndPuncttrue
\mciteSetBstMidEndSepPunct{\mcitedefaultmidpunct}
{\mcitedefaultendpunct}{\mcitedefaultseppunct}\relax
\EndOfBibitem
\bibitem[J{\"a}rvi \latin{et~al.}(2020)J{\"a}rvi, Rinke, and Todorovi{\'c}]{Jarvi2020}
J{\"a}rvi,~J.; Rinke,~P.; Todorovi{\'c},~M. {Detecting stable adsorbates of (1S)-camphor on Cu(111) with Bayesian optimization}. \emph{Beilstein J. Nanotechnol.} \textbf{2020}, \emph{11}, 1577--1589\relax
\mciteBstWouldAddEndPuncttrue
\mciteSetBstMidEndSepPunct{\mcitedefaultmidpunct}
{\mcitedefaultendpunct}{\mcitedefaultseppunct}\relax
\EndOfBibitem
\bibitem[J{\"a}rvi \latin{et~al.}(2021)J{\"a}rvi, Alldritt, Krej{\v{c}}{\'i}, Todorovi{\'c}, Liljeroth, and Rinke]{Jarvi2021}
J{\"a}rvi,~J.; Alldritt,~B.; Krej{\v{c}}{\'i},~O.; Todorovi{\'c},~M.; Liljeroth,~P.; Rinke,~P. {Integrating Bayesian Inference with Scanning Probe Experiments for Robust Identification of Surface Adsorbate Configurations}. \emph{Adv. Funct. Mater.} \textbf{2021}, \emph{31}, 2010853\relax
\mciteBstWouldAddEndPuncttrue
\mciteSetBstMidEndSepPunct{\mcitedefaultmidpunct}
{\mcitedefaultendpunct}{\mcitedefaultseppunct}\relax
\EndOfBibitem
\bibitem[Fang \latin{et~al.}(2021)Fang, Makkonen, Todorovi{\'c}, Rinke, and Chen]{Fang2021}
Fang,~L.; Makkonen,~E.; Todorovi{\'c},~M.; Rinke,~P.; Chen,~X. {Efficient Amino Acid Conformer Search with Bayesian Optimization}. \emph{J. Chem. Theory Comput.} \textbf{2021}, \emph{17}, 1955--1966\relax
\mciteBstWouldAddEndPuncttrue
\mciteSetBstMidEndSepPunct{\mcitedefaultmidpunct}
{\mcitedefaultendpunct}{\mcitedefaultseppunct}\relax
\EndOfBibitem
\bibitem[Sobol'(1967)]{sobol1967distribution}
Sobol',~I.~M. {On the distribution of points in a cube and the approximate evaluation of integrals}. \emph{USSR Comput. Math. Math. Phys.} \textbf{1967}, \emph{7}, 86--112\relax
\mciteBstWouldAddEndPuncttrue
\mciteSetBstMidEndSepPunct{\mcitedefaultmidpunct}
{\mcitedefaultendpunct}{\mcitedefaultseppunct}\relax
\EndOfBibitem
\bibitem[Rasmussen and Williams(2006)Rasmussen, and Williams]{rasmussen2006gaussian}
Rasmussen,~C.~E.; Williams,~C. K.~I. \emph{{Gaussian Processes for Machine Learning}}; Adaptive Computation and Machine Learning; MIT Press: Cambridge, MA, 2006\relax
\mciteBstWouldAddEndPuncttrue
\mciteSetBstMidEndSepPunct{\mcitedefaultmidpunct}
{\mcitedefaultendpunct}{\mcitedefaultseppunct}\relax
\EndOfBibitem
\bibitem[Blum \latin{et~al.}(2009)Blum, Gehrke, Hanke, Havu, Havu, Ren, Reuter, and Scheffler]{blum2009}
Blum,~V.; Gehrke,~R.; Hanke,~F.; Havu,~P.; Havu,~V.; Ren,~X.; Reuter,~K.; Scheffler,~M. {Ab initio molecular simulations with numeric atom-centered orbitals}. \emph{Comput. Phys. Commun.} \textbf{2009}, \emph{180}, 2175--2196\relax
\mciteBstWouldAddEndPuncttrue
\mciteSetBstMidEndSepPunct{\mcitedefaultmidpunct}
{\mcitedefaultendpunct}{\mcitedefaultseppunct}\relax
\EndOfBibitem
\bibitem[Abbott \latin{et~al.}(2026)Abbott, Mera~Acosta, Akkoush, Ambrosetti, Atalla, Bagrets, Behler, Berger, Bertschi, Bieniek, Bj{\"o}rk, Blum, Bohloul, Box, Boyer, Brambila, Bramley, Bryenton, Camarasa-G{\'o}mez, Carbogno, Caruso, Chutia, Ceriotti, Cs{\'a}nyi, Dawson, Delesma, Della~Sala, Delley, DiStasio, Dragoumi, Driessen, Dvorak, Erker, Evers, Fabiano, Farrow, Fiebig, Filser, Foppa, Gallandi, Garcia, Gehrke, Ghan, Ghiringhelli, Glass, Goedecker, Golze, Gramzow, Green, Grisafi, Gr{\"u}neis, G{\"u}nzl, Gutzeit, Hall, Hanke, Havu, He, Hekele, Hellman, Herath, Hermann, Hernang{\'o}mez-P{\'e}rez, Hofmann, Hoja, Hollweger, H{\"o}rmann, Hourahine, How, Huhn, H{\"u}lsberg, Jacob, Panahian~Jand, Jiang, Johnson, J{\"u}rgens, Kahk, Kanai, Kang, Karpov, Keller, Kempt, Khan, Kick, Klein, Kloppenburg, Knoll, Knoop, Knuth, K{\"o}cher, Kockl{\"a}uner, Kokott, K{\"o}rzd{\"o}rfer, Kowalski, Kratzer, K{\r{u}}s, Laasner, Lang, Lange, Langer, Larsen, Lederer, Lehtola, Lenz-Himmer, Leucke, Levchenko, Lewis, von Lilienfeld,
  Lion, Lipsunen, Lischner, Litman, Liu, Liu, Liu, Logsdail, Lorke, Lou, Mandzhieva, Marek, Margraf, Maurer, Melson, Merz, Meyer, Michelitsch, Mizoguchi, Moerman, Morgan, Morgenstein, Moussa, Nair, Nemec, Oberhofer, Otero-de-la Roza, Panad{\'e}s-Barrueta, Patlolla, Pogodaeva, P{\"o}ppl, Price, Purcell, Quan, Raimbault, Rampp, Rasim, Redmer, Ren, Reuter, Richter, Ringe, Rinke, Rittmeyer, Rivera-Arrieta, Ropo, Rossi, Ruiz, Rybin, Sanfilippo, Scheffler, Scheurer, Schober, Schubert, Shen, Shepard, Shang, Shibata, Sobolev, Song, Soon, Speckhard, Stishenko, Stocco, Tahir, Takahara, Tang, Tang, Theis, Theiss, Tkatchenko, Todorovi{\'c}, Trenins, Unke, V{\'a}zquez-Mayagoitia, van Vuren, Waldschmidt, Wang, Wang, Wieferink, Wilhelm, Woodley, Xu, Xu, Yao, Yao, Yoon, Yu, Yuan, Zacharias, Zhang, Zhang, Zhang, Zhang, Zhao, Zhao, Zhou, Zhou, and Zhu]{abbott2026}
Abbott,~J.~W.; Mera~Acosta,~C.; Akkoush,~A.; Ambrosetti,~A.; Atalla,~V.; Bagrets,~A.; Behler,~J.; Berger,~D.; Bertschi,~H.; Bieniek,~B.; Bj{\"o}rk,~J.; Blum,~V.; Bohloul,~S.; Box,~C.~L.; Boyer,~N.; Brambila,~D.~S.; Bramley,~G.~A.; Bryenton,~K.~R.; Camarasa-G{\'o}mez,~M.; Carbogno,~C.; Caruso,~F.; Chutia,~S.; Ceriotti,~M.; Cs{\'a}nyi,~G.; Dawson,~W.; Delesma,~F.~A.; Della~Sala,~F.; Delley,~B.; DiStasio,~R.~A.,~Jr.; Dragoumi,~M.; Driessen,~S.; Dvorak,~M.; Erker,~S.; Evers,~F.; Fabiano,~E.; Farrow,~M.~R.; Fiebig,~F.; Filser,~J.; Foppa,~L.; Gallandi,~L.; Garcia,~A.; Gehrke,~R.; Ghan,~S.; Ghiringhelli,~L.~M.; Glass,~M.; Goedecker,~S.; Golze,~D.; Gramzow,~M.; Green,~J.~A.; Grisafi,~A.; Gr{\"u}neis,~A.; G{\"u}nzl,~J.; Gutzeit,~S.; Hall,~S.~J.; Hanke,~F.; Havu,~V.; He,~X.; Hekele,~J.; Hellman,~O.; Herath,~U.; Hermann,~J.; Hernang{\'o}mez-P{\'e}rez,~D.; Hofmann,~O.~T.; Hoja,~J.; Hollweger,~S.; H{\"o}rmann,~L.; Hourahine,~B.; How,~W.~B.; Huhn,~W.~P.; H{\"u}lsberg,~M.; Jacob,~T.; Panahian~Jand,~S.; Jiang,~H.;
  Johnson,~E.~R.; J{\"u}rgens,~W.; Kahk,~J.~M.; Kanai,~Y.; Kang,~K.; Karpov,~P.; Keller,~E.; Kempt,~R.; Khan,~D.; Kick,~M.; Klein,~B.~P.; Kloppenburg,~J.; Knoll,~A.; Knoop,~F.; Knuth,~F.; K{\"o}cher,~S.~S.; Kockl{\"a}uner,~J.; Kokott,~S.; K{\"o}rzd{\"o}rfer,~T.; Kowalski,~H.-H.; Kratzer,~P.; K{\r{u}}s,~P.; Laasner,~R.; Lang,~B.; Lange,~B.; Langer,~M.~F.; Larsen,~A.~H.; Lederer,~H.; Lehtola,~S.; Lenz-Himmer,~M.-O.; Leucke,~M.; Levchenko,~S.; Lewis,~A.~M.; von Lilienfeld,~O.~A.; Lion,~K.; Lipsunen,~W.; Lischner,~J.; Litman,~Y.; Liu,~C.; Liu,~Q.-L.; Liu,~S.; Logsdail,~A.~J.; Lorke,~M.; Lou,~Z.; Mandzhieva,~I.; Marek,~A.; Margraf,~J.~T.; Maurer,~R.~J.; Melson,~T.; Merz,~F.; Meyer,~J.; Michelitsch,~G.~S.; Mizoguchi,~T.; Moerman,~E.; Morgan,~D.; Morgenstein,~J.; Moussa,~J.; Nair,~A.~S.; Nemec,~L.; Oberhofer,~H.; Otero-de-la Roza,~A.; Panad{\'e}s-Barrueta,~R.~L.; Patlolla,~T.; Pogodaeva,~M.; P{\"o}ppl,~A.; Price,~A. J.~A.; Purcell,~T. A.~R.; Quan,~J.; Raimbault,~N.; Rampp,~M.; Rasim,~K.; Redmer,~R.; Ren,~X.;
  Reuter,~K.; Richter,~N.~A.; Ringe,~S.; Rinke,~P.; Rittmeyer,~S.~P.; Rivera-Arrieta,~H.~I.; Ropo,~M.; Rossi,~M.; Ruiz,~V.; Rybin,~N.; Sanfilippo,~A.; Scheffler,~M.; Scheurer,~C.; Schober,~C.; Schubert,~F.; Shen,~T.; Shepard,~C.; Shang,~H.; Shibata,~K.; Sobolev,~A.; Song,~R.; Soon,~A.; Speckhard,~D.~T.; Stishenko,~P.~V.; Stocco,~E.; Tahir,~M.~N.; Takahara,~I.; Tang,~J.; Tang,~Z.; Theis,~T.; Theiss,~F.; Tkatchenko,~A.; Todorovi{\'c},~M.; Trenins,~G.; Unke,~O.~T.; V{\'a}zquez-Mayagoitia,~{\'A}.; van Vuren,~O.; Waldschmidt,~D.; Wang,~H.; Wang,~Y.; Wieferink,~J.; Wilhelm,~J.; Woodley,~S.; Xu,~J.; Xu,~Y.; Yao,~Y.; Yao,~Y.; Yoon,~M.; Yu,~V. W.-z.; Yuan,~Z.; Zacharias,~M.; Zhang,~I.~Y.; Zhang,~M.-Y.; Zhang,~W.; Zhang,~X.; Zhao,~R.; Zhao,~S.; Zhou,~R.; Zhou,~Y.; Zhu,~T. {Roadmap on advancements of the FHI-aims software package}. \emph{Electron. Struct.} \textbf{2026}, \emph{8}, 042501\relax
\mciteBstWouldAddEndPuncttrue
\mciteSetBstMidEndSepPunct{\mcitedefaultmidpunct}
{\mcitedefaultendpunct}{\mcitedefaultseppunct}\relax
\EndOfBibitem
\bibitem[Weigend \latin{et~al.}(1998)Weigend, H{\"a}ser, Patzelt, and Ahlrichs]{rimp2_weigend98}
Weigend,~F.; H{\"a}ser,~M.; Patzelt,~H.; Ahlrichs,~R. {RI-MP2: optimized auxiliary basis sets and demonstration of efficiency}. \emph{Chem. Phys. Lett.} \textbf{1998}, \emph{294}, 143--152\relax
\mciteBstWouldAddEndPuncttrue
\mciteSetBstMidEndSepPunct{\mcitedefaultmidpunct}
{\mcitedefaultendpunct}{\mcitedefaultseppunct}\relax
\EndOfBibitem
\bibitem[Ren \latin{et~al.}(2012)Ren, Rinke, Blum, Wieferink, Tkatchenko, Sanfilippo, Reuter, and Scheffler]{Ren2012}
Ren,~X.; Rinke,~P.; Blum,~V.; Wieferink,~J.; Tkatchenko,~A.; Sanfilippo,~A.; Reuter,~K.; Scheffler,~M. {Resolution-of-identity approach to Hartree--Fock, hybrid density functionals, RPA, MP2 and $GW$ with numeric atom-centered orbital basis functions}. \emph{New J. Phys.} \textbf{2012}, \emph{14}, 053020\relax
\mciteBstWouldAddEndPuncttrue
\mciteSetBstMidEndSepPunct{\mcitedefaultmidpunct}
{\mcitedefaultendpunct}{\mcitedefaultseppunct}\relax
\EndOfBibitem
\bibitem[Azizi \latin{et~al.}(2023)Azizi, Wilhelm, Golze, Giantomassi, Panad{\'e}s-Barrueta, Delesma, Buccheri, Gulans, Rinke, Draxl, and Gonze]{Azizi2023}
Azizi,~M.; Wilhelm,~J.; Golze,~D.; Giantomassi,~M.; Panad{\'e}s-Barrueta,~R.~L.; Delesma,~F.~A.; Buccheri,~A.; Gulans,~A.; Rinke,~P.; Draxl,~C.; Gonze,~X. {Time-frequency component of the GreenX library: minimax grids for efficient RPA and $GW$ calculations}. \emph{J. Open Source Softw.} \textbf{2023}, \emph{8}, 5570\relax
\mciteBstWouldAddEndPuncttrue
\mciteSetBstMidEndSepPunct{\mcitedefaultmidpunct}
{\mcitedefaultendpunct}{\mcitedefaultseppunct}\relax
\EndOfBibitem
\bibitem[Talman(1984)]{Talman1984}
Talman,~J.~D. {Numerical calculation of four-center Coulomb integrals}. \emph{J. Chem. Phys.} \textbf{1984}, \emph{80}, 2000--2008\relax
\mciteBstWouldAddEndPuncttrue
\mciteSetBstMidEndSepPunct{\mcitedefaultmidpunct}
{\mcitedefaultendpunct}{\mcitedefaultseppunct}\relax
\EndOfBibitem
\bibitem[Talman(2003)]{Talman2003}
Talman,~J.~D. {Numerical methods for multicenter integrals for numerically defined basis functions applied in molecular calculations}. \emph{Int. J. Quantum Chem.} \textbf{2003}, \emph{93}, 72--90\relax
\mciteBstWouldAddEndPuncttrue
\mciteSetBstMidEndSepPunct{\mcitedefaultmidpunct}
{\mcitedefaultendpunct}{\mcitedefaultseppunct}\relax
\EndOfBibitem
\bibitem[Talman(2007)]{Talman2007}
Talman,~J.~D. {Multipole expansions for numerical orbital products}. \emph{Int. J. Quantum Chem.} \textbf{2007}, \emph{107}, 1578--1584\relax
\mciteBstWouldAddEndPuncttrue
\mciteSetBstMidEndSepPunct{\mcitedefaultmidpunct}
{\mcitedefaultendpunct}{\mcitedefaultseppunct}\relax
\EndOfBibitem
\bibitem[Talman(2011)]{Talman2011}
Talman,~J.~D. {Multipole expansions of orbital products about an intermediate center}. \emph{Int. J. Quantum Chem.} \textbf{2011}, \emph{111}, 2221--2227\relax
\mciteBstWouldAddEndPuncttrue
\mciteSetBstMidEndSepPunct{\mcitedefaultmidpunct}
{\mcitedefaultendpunct}{\mcitedefaultseppunct}\relax
\EndOfBibitem
\bibitem[Marek \latin{et~al.}(2014)Marek, Blum, Johanni, Havu, Lang, Auckenthaler, Heinecke, Bungartz, and Lederer]{ELPA}
Marek,~A.; Blum,~V.; Johanni,~R.; Havu,~V.; Lang,~B.; Auckenthaler,~T.; Heinecke,~A.; Bungartz,~H.-J.; Lederer,~H. {The ELPA library: scalable parallel eigenvalue solutions for electronic structure theory and computational science}. \emph{J. Phys.: Condens. Matter} \textbf{2014}, \emph{26}, 213201\relax
\mciteBstWouldAddEndPuncttrue
\mciteSetBstMidEndSepPunct{\mcitedefaultmidpunct}
{\mcitedefaultendpunct}{\mcitedefaultseppunct}\relax
\EndOfBibitem
\bibitem[Kwasniewski \latin{et~al.}(2019)Kwasniewski, Kabi{\'c}, Besta, VandeVondele, Solc{\`a}, and Hoefler]{cosma}
Kwasniewski,~G.; Kabi{\'c},~M.; Besta,~M.; VandeVondele,~J.; Solc{\`a},~R.; Hoefler,~T. {Red-blue pebbling revisited: near optimal parallel matrix-matrix multiplication}. Proceedings of the International Conference for High Performance Computing, Networking, Storage and Analysis. 2019; pp 1--22\relax
\mciteBstWouldAddEndPuncttrue
\mciteSetBstMidEndSepPunct{\mcitedefaultmidpunct}
{\mcitedefaultendpunct}{\mcitedefaultseppunct}\relax
\EndOfBibitem
\bibitem[K{\r{u}}s \latin{et~al.}(2019)K{\r{u}}s, Marek, K{\"o}cher, Kowalski, Carbogno, Scheurer, Reuter, Scheffler, and Lederer]{ELPA_GPU}
K{\r{u}}s,~P.; Marek,~A.; K{\"o}cher,~S.~S.; Kowalski,~H.-H.; Carbogno,~C.; Scheurer,~C.; Reuter,~K.; Scheffler,~M.; Lederer,~H. {Optimizations of the eigensolvers in the ELPA library}. \emph{Parallel Comput.} \textbf{2019}, \emph{85}, 167--177\relax
\mciteBstWouldAddEndPuncttrue
\mciteSetBstMidEndSepPunct{\mcitedefaultmidpunct}
{\mcitedefaultendpunct}{\mcitedefaultseppunct}\relax
\EndOfBibitem
\bibitem[Delesma \latin{et~al.}(2025)Delesma, Leucke, Rinke, and Golze]{nomadrepo}
Delesma,~F.~A.; Leucke,~M.; Rinke,~P.; Golze,~D. {Massively Parallel Low-Scaling Random Phase Approximation for Large Finite Systems: Application to Covalent Organic Frameworks – Input and Output Files}. Dataset in NOMAD repository, 2025; DOI will be provided during the revision proccess.\relax
\mciteBstWouldAddEndPunctfalse
\mciteSetBstMidEndSepPunct{\mcitedefaultmidpunct}
{}{\mcitedefaultseppunct}\relax
\EndOfBibitem
\bibitem[Perdew \latin{et~al.}(1996)Perdew, Burke, and Ernzerhof]{PBE_orig}
Perdew,~J.~P.; Burke,~K.; Ernzerhof,~M. {Generalized Gradient Approximation Made Simple}. \emph{Phys. Rev. Lett.} \textbf{1996}, \emph{77}, 3865--3868\relax
\mciteBstWouldAddEndPuncttrue
\mciteSetBstMidEndSepPunct{\mcitedefaultmidpunct}
{\mcitedefaultendpunct}{\mcitedefaultseppunct}\relax
\EndOfBibitem
\bibitem[Perdew \latin{et~al.}(1997)Perdew, Burke, and Ernzerhof]{PBE_orig_erratum}
Perdew,~J.~P.; Burke,~K.; Ernzerhof,~M. {Generalized Gradient Approximation Made Simple [Phys. Rev. Lett. 77, 3865 (1996)]}. \emph{Phys. Rev. Lett.} \textbf{1997}, \emph{78}, 1396\relax
\mciteBstWouldAddEndPuncttrue
\mciteSetBstMidEndSepPunct{\mcitedefaultmidpunct}
{\mcitedefaultendpunct}{\mcitedefaultseppunct}\relax
\EndOfBibitem
\bibitem[Dunning(1989)]{Dunning1989}
Dunning,~T.~H. {Gaussian basis sets for use in correlated molecular calculations. I. The atoms boron through neon and hydrogen}. \emph{J. Chem. Phys.} \textbf{1989}, \emph{90}, 1007--1023\relax
\mciteBstWouldAddEndPuncttrue
\mciteSetBstMidEndSepPunct{\mcitedefaultmidpunct}
{\mcitedefaultendpunct}{\mcitedefaultseppunct}\relax
\EndOfBibitem
\bibitem[Sp{\aa}ngberg()]{SpangbergErgo}
Sp{\aa}ngberg,~D. {Water Cluster Geometries (ErgoSCF website)}. \url{https://www.ergoscf.org/xyz/h2o.php}, accessed 2026-12\relax
\mciteBstWouldAddEndPuncttrue
\mciteSetBstMidEndSepPunct{\mcitedefaultmidpunct}
{\mcitedefaultendpunct}{\mcitedefaultseppunct}\relax
\EndOfBibitem
\bibitem[Maurer \latin{et~al.}(2012)Maurer, Lambrecht, Flaig, and Ochsenfeld]{Maurer2012}
Maurer,~S.~A.; Lambrecht,~D.~S.; Flaig,~D.; Ochsenfeld,~C. {Distance-dependent Schwarz-based integral estimates for two-electron integrals: Reliable tightness vs. rigorous upper bounds}. \emph{J. Chem. Phys.} \textbf{2012}, \emph{136}, 144107\relax
\mciteBstWouldAddEndPuncttrue
\mciteSetBstMidEndSepPunct{\mcitedefaultmidpunct}
{\mcitedefaultendpunct}{\mcitedefaultseppunct}\relax
\EndOfBibitem
\bibitem[K{\"u}hne \latin{et~al.}(2020)K{\"u}hne, Iannuzzi, Del~Ben, Rybkin, Seewald, Stein, Laino, Khaliullin, Sch{\"u}tt, Schiffmann, Golze, Wilhelm, Chulkov, Bani-Hashemian, Weber, Bor{\v{s}}tnik, Taillefumier, Jakobovits, Lazzaro, Pabst, M{\"u}ller, Schade, Guidon, Andermatt, Holmberg, Schenter, Hehn, Bussy, Belleflamme, Tabacchi, Gl{\"o}{\ss}, Lass, Bethune, Mundy, Plessl, Watkins, VandeVondele, Krack, and Hutter]{Kuhne2020}
K{\"u}hne,~T.~D.; Iannuzzi,~M.; Del~Ben,~M.; Rybkin,~V.~V.; Seewald,~P.; Stein,~F.; Laino,~T.; Khaliullin,~R.~Z.; Sch{\"u}tt,~O.; Schiffmann,~F.; Golze,~D.; Wilhelm,~J.; Chulkov,~S.; Bani-Hashemian,~M.~H.; Weber,~V.; Bor{\v{s}}tnik,~U.; Taillefumier,~M.; Jakobovits,~A.~S.; Lazzaro,~A.; Pabst,~H.; M{\"u}ller,~T.; Schade,~R.; Guidon,~M.; Andermatt,~S.; Holmberg,~N.; Schenter,~G.~K.; Hehn,~A.; Bussy,~A.; Belleflamme,~F.; Tabacchi,~G.; Gl{\"o}{\ss},~A.; Lass,~M.; Bethune,~I.; Mundy,~C.~J.; Plessl,~C.; Watkins,~M.; VandeVondele,~J.; Krack,~M.; Hutter,~J. {CP2K: An electronic structure and molecular dynamics software package -- Quickstep: Efficient and accurate electronic structure calculations}. \emph{J. Chem. Phys.} \textbf{2020}, \emph{152}, 194103\relax
\mciteBstWouldAddEndPuncttrue
\mciteSetBstMidEndSepPunct{\mcitedefaultmidpunct}
{\mcitedefaultendpunct}{\mcitedefaultseppunct}\relax
\EndOfBibitem
\bibitem[Lukose \latin{et~al.}(2011)Lukose, Kuc, and Heine]{Lukose2011}
Lukose,~B.; Kuc,~A.; Heine,~T. {The Structure of Layered Covalent-Organic Frameworks}. \emph{Chem. - Eur. J.} \textbf{2011}, \emph{17}, 2388--2392\relax
\mciteBstWouldAddEndPuncttrue
\mciteSetBstMidEndSepPunct{\mcitedefaultmidpunct}
{\mcitedefaultendpunct}{\mcitedefaultseppunct}\relax
\EndOfBibitem
\bibitem[Boys and Bernardi(1970)Boys, and Bernardi]{BoysBernardi1970}
Boys,~S.~F.; Bernardi,~F. {The calculation of small molecular interactions by the differences of separate total energies. Some procedures with reduced errors}. \emph{Mol. Phys.} \textbf{1970}, \emph{19}, 553--566\relax
\mciteBstWouldAddEndPuncttrue
\mciteSetBstMidEndSepPunct{\mcitedefaultmidpunct}
{\mcitedefaultendpunct}{\mcitedefaultseppunct}\relax
\EndOfBibitem
\bibitem[Bauer \latin{et~al.}(2024)Bauer, Kenter, Lass, Mazur, Meyer, Nitsche, Riebler, Schade, Schwarz, Winnwa, Wiens, Wu, Plessl, and Simon]{noctua2}
Bauer,~C.; Kenter,~T.; Lass,~M.; Mazur,~L.; Meyer,~M.; Nitsche,~H.; Riebler,~H.; Schade,~R.; Schwarz,~M.; Winnwa,~N.; Wiens,~A.; Wu,~X.; Plessl,~C.; Simon,~J. {Noctua 2 Supercomputer}. \emph{J. Large-Scale Res. Facil.} \textbf{2024}, \emph{9}, DOI: 10.17815/jlsrf-8-187\relax
\mciteBstWouldAddEndPuncttrue
\mciteSetBstMidEndSepPunct{\mcitedefaultmidpunct}
{\mcitedefaultendpunct}{\mcitedefaultseppunct}\relax
\EndOfBibitem
\bibitem[{J{\"u}lich Supercomputing Centre.}(2021)]{JUWELS}
{J{\"u}lich Supercomputing Centre.} {JUWELS Cluster and Booster: Exascale Pathfinder with Modular Supercomputing Architecture at Juelich Supercomputing Centre}. \emph{J. Large-Scale Res. Facil.} \textbf{2021}, \emph{7}, A183\relax
\mciteBstWouldAddEndPuncttrue
\mciteSetBstMidEndSepPunct{\mcitedefaultmidpunct}
{\mcitedefaultendpunct}{\mcitedefaultseppunct}\relax
\EndOfBibitem
\bibitem[{J{\"u}lich Supercomputing Centre.}(2024)]{JUPITER}
{J{\"u}lich Supercomputing Centre.} {JUPITER -- JU Pioneer for Innovative and Transformative Exascale Research}. EuroHPC Joint Undertaking, Forschungszentrum J{\"u}lich, 2024; \url{https://www.fz-juelich.de/en/jsc/systems/supercomputers/jupiter}, accessed 2026-12-23\relax
\mciteBstWouldAddEndPuncttrue
\mciteSetBstMidEndSepPunct{\mcitedefaultmidpunct}
{\mcitedefaultendpunct}{\mcitedefaultseppunct}\relax
\EndOfBibitem
\bibitem[Azizi \latin{et~al.}(2024)Azizi, Wilhelm, Golze, Delesma, Panad{\'e}s-Barrueta, Rinke, Giantomassi, and Gonze]{Minimax_prb}
Azizi,~M.; Wilhelm,~J.; Golze,~D.; Delesma,~F.~A.; Panad{\'e}s-Barrueta,~R.~L.; Rinke,~P.; Giantomassi,~M.; Gonze,~X. {Validation of the GreenX library time-frequency component for efficient $GW$ and RPA calculations}. \emph{Phys. Rev. B} \textbf{2024}, \emph{109}, 245101\relax
\mciteBstWouldAddEndPuncttrue
\mciteSetBstMidEndSepPunct{\mcitedefaultmidpunct}
{\mcitedefaultendpunct}{\mcitedefaultseppunct}\relax
\EndOfBibitem
\bibitem[Wilhelm \latin{et~al.}(2018)Wilhelm, Golze, Talirz, Hutter, and Pignedoli]{Wilhelm2018}
Wilhelm,~J.; Golze,~D.; Talirz,~L.; Hutter,~J.; Pignedoli,~C.~A. {Toward $GW$ Calculations on Thousands of Atoms}. \emph{J. Phys. Chem. Lett.} \textbf{2018}, \emph{9}, 306--312\relax
\mciteBstWouldAddEndPuncttrue
\mciteSetBstMidEndSepPunct{\mcitedefaultmidpunct}
{\mcitedefaultendpunct}{\mcitedefaultseppunct}\relax
\EndOfBibitem
\bibitem[Wilhelm \latin{et~al.}(2021)Wilhelm, Seewald, and Golze]{Wilhelm2021}
Wilhelm,~J.; Seewald,~P.; Golze,~D. {Low-Scaling $GW$ with Benchmark Accuracy and Application to Phosphorene Nanosheets}. \emph{J. Chem. Theory Comput.} \textbf{2021}, \emph{17}, 1662--1677\relax
\mciteBstWouldAddEndPuncttrue
\mciteSetBstMidEndSepPunct{\mcitedefaultmidpunct}
{\mcitedefaultendpunct}{\mcitedefaultseppunct}\relax
\EndOfBibitem
\bibitem[Peter \latin{et~al.}(2025)Peter, M{\"u}ller, and Trautmann]{nics2025}
Peter,~C., M{\"u}ller,~M., Trautmann,~A., Eds. \emph{{NIC Symposium 2025 Proceedings}}; Publication Series of the John von Neumann Institute for Computing (NIC), NIC Series; Forschungszentrum J{\"u}lich GmbH, Zentralbibliothek, Verlag: J{\"u}lich, 2025; Vol.~52\relax
\mciteBstWouldAddEndPuncttrue
\mciteSetBstMidEndSepPunct{\mcitedefaultmidpunct}
{\mcitedefaultendpunct}{\mcitedefaultseppunct}\relax
\EndOfBibitem
\bibitem[Grimme \latin{et~al.}(2010)Grimme, Antony, Ehrlich, and Krieg]{Grimme2010}
Grimme,~S.; Antony,~J.; Ehrlich,~S.; Krieg,~H. {A consistent and accurate \textit{ab initio} parametrization of density functional dispersion correction (DFT-D) for the 94 elements H-Pu}. \emph{J. Chem. Phys.} \textbf{2010}, \emph{132}, 154104\relax
\mciteBstWouldAddEndPuncttrue
\mciteSetBstMidEndSepPunct{\mcitedefaultmidpunct}
{\mcitedefaultendpunct}{\mcitedefaultseppunct}\relax
\EndOfBibitem
\bibitem[Grimme \latin{et~al.}(2011)Grimme, Ehrlich, and Goerigk]{Grimme2011}
Grimme,~S.; Ehrlich,~S.; Goerigk,~L. {Effect of the damping function in dispersion corrected density functional theory}. \emph{J. Comput. Chem.} \textbf{2011}, \emph{32}, 1456--1465\relax
\mciteBstWouldAddEndPuncttrue
\mciteSetBstMidEndSepPunct{\mcitedefaultmidpunct}
{\mcitedefaultendpunct}{\mcitedefaultseppunct}\relax
\EndOfBibitem
\bibitem[Zhang \latin{et~al.}(2022)Zhang, Polo{\v{z}}ij, and Heine]{Zhang2022}
Zhang,~Y.; Polo{\v{z}}ij,~M.; Heine,~T. {Statistical Representation of Stacking Disorder in Layered Covalent Organic Frameworks}. \emph{Chem. Mater.} \textbf{2022}, \emph{34}, 2376--2381\relax
\mciteBstWouldAddEndPuncttrue
\mciteSetBstMidEndSepPunct{\mcitedefaultmidpunct}
{\mcitedefaultendpunct}{\mcitedefaultseppunct}\relax
\EndOfBibitem
\bibitem[Winkler \latin{et~al.}(2021)Winkler, Kamencek, and Zojer]{Winkler2021}
Winkler,~C.; Kamencek,~T.; Zojer,~E. {Understanding the origin of serrated stacking motifs in planar two-dimensional covalent organic frameworks}. \emph{Nanoscale} \textbf{2021}, \emph{13}, 9339--9353\relax
\mciteBstWouldAddEndPuncttrue
\mciteSetBstMidEndSepPunct{\mcitedefaultmidpunct}
{\mcitedefaultendpunct}{\mcitedefaultseppunct}\relax
\EndOfBibitem
\bibitem[Steentjes and Zojer(2025)Steentjes, and Zojer]{Steentjes2025}
Steentjes,~R.; Zojer,~E. {Stacking in Layered Covalent Organic Frameworks: A Computational Approach and PXRD Reference Guide}. \emph{Int. J. Mol. Sci.} \textbf{2025}, \emph{26}, 9222\relax
\mciteBstWouldAddEndPuncttrue
\mciteSetBstMidEndSepPunct{\mcitedefaultmidpunct}
{\mcitedefaultendpunct}{\mcitedefaultseppunct}\relax
\EndOfBibitem
\bibitem[Ren \latin{et~al.}(2013)Ren, Rinke, Scuseria, and Scheffler]{Ren2013}
Ren,~X.; Rinke,~P.; Scuseria,~G.~E.; Scheffler,~M. {Renormalized second-order perturbation theory for the electron correlation energy: Concept, implementation, and benchmarks}. \emph{Phys. Rev. B} \textbf{2013}, \emph{88}, 035120\relax
\mciteBstWouldAddEndPuncttrue
\mciteSetBstMidEndSepPunct{\mcitedefaultmidpunct}
{\mcitedefaultendpunct}{\mcitedefaultseppunct}\relax
\EndOfBibitem
\end{mcitethebibliography}




\end{document}